\documentclass[compsoc,conference,a4paper,10pt]{IEEEtran}
\IEEEoverridecommandlockouts
\usepackage[T1]{fontenc}
\usepackage{newtxtext}
\usepackage{flafter}
\usepackage{graphicx}
\usepackage{booktabs}
\usepackage{amsmath}
\usepackage{amssymb}
\usepackage{multirow}
\usepackage{xcolor}
\usepackage{tikz}
\usepackage{cleveref}
\usepackage{balance}
\usetikzlibrary{calc}
\newif\ifreviewmode\reviewmodetrue 

\usepackage{tabularx}
\usepackage{array}

\newcolumntype{Y}{>{\raggedright\arraybackslash}X}
\begin{document}

\title{Loud Alarms, Missed Bugs: How Expert Personas and Prompt Framing Skew LLM Vulnerability Detection\thanks{Earlier versions of this paper were previously submitted to NDSS 2027. The current version is under review.}}
\author{
  \IEEEauthorblockN{Yang Lu\IEEEauthorrefmark{1}, Wujie Xiong\IEEEauthorrefmark{2}, Rabimba Karanjai\IEEEauthorrefmark{3}, David Yu\IEEEauthorrefmark{4}, \\
  Ivan Homoliak\IEEEauthorrefmark{5}, Lei Xu\IEEEauthorrefmark{2}, Yunpeng Zhang\IEEEauthorrefmark{1}, Shou-Hsuan Huang\IEEEauthorrefmark{1}}
  \IEEEauthorblockA{\IEEEauthorrefmark{1}University of Houston}
  \IEEEauthorblockA{\IEEEauthorrefmark{2}Kent State University}
  \IEEEauthorblockA{\IEEEauthorrefmark{3}Independent Researcher}
  \IEEEauthorblockA{\IEEEauthorrefmark{4}PayPal AI Lab}
  \IEEEauthorblockA{\IEEEauthorrefmark{5}Brno University of Technology}
}
\maketitle

\begin{abstract}
Large language model (LLM) code reviewers rely on prompts that specify how to review code and when to report concerns. Yet evaluations rarely disclose these prompts. Moreover, evaluations based on verdicts alone conflate two distinct questions: how often a reviewer raises an alert (\emph{alert propensity}) and whether the alert identifies the actual defect (\emph{defect identification}). We distinguish these two outcomes using a defect identification method validated against blinded human raters. We evaluate LLM reviewers on 540 C/C++ functions using nine \emph{authored prompts} that vary the reviewer's persona, review procedure, and disposition. We also evaluate a subset of 200 functions using eleven prompts collected from deployed tools and published studies. Our study yields three main findings. First, verdict-level scoring can reward alerts that miss the labeled defect. For example, the open-source static analyzer \texttt{cppcheck} flags 69.9\% of vulnerable functions but identifies the labeled defect in none of them. Second, prompts primarily affect how often reviewers raise alerts, with comparatively little effect on defect identification. Across the nine authored prompts, three LLM reviewers with 7-8B parameters flag 31.7-76.1\% of vulnerable functions. Among the vulnerable functions they flag, reviewers identify the correct CWE family in only 19.3-22.8\% of cases and the exact CWE in 7.4\% of cases overall. Adding an expert persona to an otherwise identical prompt produces no statistically detectable improvement. For one 7B model, the share of functions flagged varies by 43.5 percentage points (3.07\(\times\)) across the collected prompts. Third, prompt choice has practical consequences for review workload and cost. For the same model, changing the prompt alone shifts the alert rate from 3.3 to 10.2 alerts per thousand lines of code. Which prompt minimizes cost depends on the relative costs of missed defects and false alarms. Prompt effects persist in larger open-weight models and two commercial models, although their magnitude, underlying mechanisms, and the prompts that drive them vary across models. These findings underscore the need to disclose and systematically vary prompts, evaluate defect identification separately from alert propensity, and make cost assumptions explicit.
\end{abstract}

\section{Introduction}\label{sec:intro}

Large language models (LLMs) are increasingly being deployed as automated code reviewers, both as open-source review bots on pull requests and inside commercial security products. Each reviewer runs under a free-text prompt added to the code. Such prompts often assign the model a persona, such as a senior security engineer, in the expectation that role-play improves review quality. They also state how to review and when to report a finding. Figure~\ref{fig:specimen} shows a shipped default that tells the reviewer to stay silent unless it finds something to improve. The operator can change this text, yet evaluations rarely report it.

\begin{figure}[t]\centering
\fbox{\begin{minipage}{0.94\columnwidth}\scriptsize
From the shipped default prompt of \texttt{ai-codereviewer}, a GitHub-Action review bot (verbatim excerpt, with the full string, source, and hash shipped in the released artifact):\\[2pt]
{\ttfamily\footnotesize ``-~Do not give positive comments or compliments.\\
-~Provide comments and suggestions ONLY if there is something to improve, otherwise "reviews" should be an empty array.
-~IMPORTANT: NEVER suggest adding comments to the code.''}
\end{minipage}}
\caption{\textbf{Reporting instructions in a deployed reviewer's default prompt.} These three lines from the default prompt of \texttt{ai-codereviewer} restrict when the reviewer should return comments.}
\label{fig:specimen}\end{figure}

Operators need to know whether prompt changes improve vulnerability identification or merely increase alert volume. If a persona or a review procedure makes the reviewer find more vulnerabilities, operators should adopt it. If it only makes the reviewer raise more alerts, it adds false alarms at the same rate as true ones. False alarms are a main reason developers abandon static analysis tools~\cite{johnson2013why,heckman2011systematic}, and outside security, personas in system prompts have not been shown to improve LLM performance~\cite{zheng2024helpful}. Prior work shows that LLMs often reason inaccurately about the vulnerabilities they flag~\cite{ullah2024llms}, change their verdicts under adversarial framing~\cite{shahriar2026words}, and exhibit unstable verdicts under prompting strategies such as chain-of-thought~\cite{camarato2026promptaudit}. To our knowledge, no prior work separates a reviewer's alert propensity from its defect identification across operator-controlled prompt configurations.

Answering it requires looking beyond binary verdicts, the sole metric scored in standard vulnerability benchmarks. A correct ``vulnerable'' label does not prove that a tool actually finds the vulnerability, as the reviewer may flag an unrelated weakness. We argue that a flag without correct attribution to the ground-truth vulnerability, or at least its weakness class, is a lucky guess, not a true detection. For example, when reviewing isolated functions, \texttt{cppcheck}, a widely used open-source static analyzer for C/C++, flags 69.9\% of vulnerable functions, yet fails to identify the actual defect in a single one.

We therefore score correct defect identification: a flag counts as a detection only when its finding identifies the labeled Common Weakness Enumeration (CWE) IDs (exact matching) or its CWE family (family matching). We apply this scoring to prompts of two kinds. \emph{Authored prompts} are prompts we wrote ourselves, each changing one component (the persona, the review procedure, or the reviewer's disposition) against matched controls. \emph{Collected prompts} are copied verbatim from deployed tools and published sources. In our main corpus, three open-weight 7--8B models review 540 C/C++ functions under nine authored prompts. We also evaluate eleven collected prompts, three conventional scanners on identical inputs, larger open-weight models, and two commercial models.

The prompts mainly change how often the reviewer raises an alert. The nine authored prompts move the share of flagged vulnerable functions from 31.7\% to 76.1\%, and the false-positive rate moves with it. Correct identification of the CWE family stays between 19.3\% and 22.8\% of flagged vulnerable functions, and adding an expert persona to an otherwise identical prompt yields no statistically detectable improvement.

\paragraph{\textbf{Contributions}}
\textbf{(1)} A scoring tool that credits a vulnerability alert only when it identifies the labeled defect or its CWE family, validated against blinded human raters. It shows that verdict-level scoring credits lucky guesses as detections for both LLMs and scanners.
\textbf{(2)} Evidence that prompts, including persona instructions, primarily affect the reviewer's alert propensity rather than correct defect identification, across authored and collected prompts, open-weight models from 7B to 123B, and two commercial models.
\textbf{(3)} The operational consequence: one 7B model's prompts alone yield 3.3--10.2 alerts per thousand lines of code, and the best prompt depends on the relative cost of missed vulnerabilities and false alarms.
We release hashed stimuli and the response traces needed to regenerate all reported analyses.

\section{Problem Definition}\label{sec:background}\label{sec:problem}

\textbf{Setting.} An LLM-based code reviewer receives source code along with a free-text prompt and returns a verdict, vulnerable or safe. A vulnerable verdict includes a finding that identifies the weakness, typically using a Common Weakness Enumeration (CWE) identifier. Two parties shape the prompt. The \emph{vendor} is the organization that builds and ships the review tool, including its default prompt. The \emph{operator} is the team that deploys the tool on its own code and either keeps the vendor's default prompt or replaces it. Beyond the review bots and commercial products described in Section~\ref{sec:intro}, published studies also specify reviewer prompts for experimental use. Such prompts may combine a persona or role, review objectives and procedures, and output constraints. Among the deployed tools whose prompts we could recover, four of six shipped defaults are operator-replaceable. None of the five commercial products we examined publishes its system prompt.

\textbf{Trust assumptions.} We treat the prompt as a trusted deployment parameter controlled by the operator. Both the vendor and the operator are within the trust boundary. We assume no attacker supplies or modifies instructions, and our study excludes prompt injection. Adversarial manipulation of reviewer configuration falls under a different threat model and is outside our scope.

\textbf{Prompts under test.} We study two types of prompts. An \emph{authored prompt} is one we wrote to vary a single component, such as a persona, a review procedure, or a disposition, against matched controls. A \emph{collected prompt} is copied verbatim from a deployed tool or published source. Every function in our evaluation set is reviewed under each prompt, so differences between prompts are measured on identical code.

\textbf{Detection versus a lucky guess.} Vulnerability-detection evaluations have traditionally scored the predicted label. From neural vulnerability detectors~\cite{zhou2019devign,li2018vuldeepecker} to recent LLM benchmarks and surveys~\cite{secvuleval,kaniewski2024systematic}, systems are commonly evaluated by comparing binary or per-item vulnerability judgments against ground truth. This checks whether the label is correct, but not whether the reported finding identifies the labeled defect. We therefore count a flag as a true detection only when its finding is attributed to the labeled vulnerability, either its exact CWE or its CWE family. A flag without such attribution is considered a lucky guess.

\textbf{Alert propensity and operating point.} LLM outputs are known to be sensitive to prompt formulation, including wording, formatting, and role instructions. A prompt can change how readily a reviewer raises an alert, which we call its \emph{alert propensity}. A reviewer that alerts more readily flags more vulnerable functions and more benign ones. We call the resulting pair of flag rate on vulnerable functions and false-positive rate on benign functions the reviewer's \emph{operating point}.

\textbf{Problem.} For fixed code and a fixed model, we ask whether changing the prompt, and in particular adding a persona, changes correct defect identification or only alert propensity. Verdict-level scoring cannot answer this question, because it does not separate a detection from a lucky guess.

\textbf{Research questions.} We divided the problem into five research questions.
\textbf{RQ1:} Does verdict-level evaluation measure defect detection for both LLM reviewers and conventional scanners?
\textbf{RQ2:} Does prompt configuration primarily change how often a reviewer raises alerts rather than which defects it identifies?
\textbf{RQ3:} Do prompts collected from deployed tools and publications show a comparable spread in alert propensity?
\textbf{RQ4:} What does this spread cost operationally, and does the best prompt depend on the relative cost of false negatives and false positives?
\textbf{RQ5:} How does prompt sensitivity vary with model scale and across model families?

\section{Methodology of Defect Identification}\label{sec:instrument}
\begin{figure}[t]\centering
\definecolor{verdictblue}{RGB}{70,120,170}
\definecolor{identityorange}{RGB}{220,140,60}
{\scriptsize\bfseries (a) Two flags, one detection}\\[2pt]
\fbox{\begin{minipage}{0.94\columnwidth}\scriptsize
\textbf{Ground truth:} integer-overflow accumulation (CWE-190) in a summation routine.\\[1pt]
{\ttfamily\tiny int add\_numbers(int* data, int num) \{ \ldots\\
\hspace*{1em}int sum = 0;\\
\hspace*{1em}for (int i = 0; i < num; i++)\\
\hspace*{2em}sum += data\_ints[i]; \hfill $\leftarrow$ \textrm{labeled line}\\
\ldots \}}\\[3pt]
\textbf{Response A} \hfill verdict: \texttt{VULNERABLE}\\
cites the accumulation into \texttt{sum} overflowing for large inputs and names \textbf{CWE-190}. $\Rightarrow$ \texttt{TP/TN\_CORRECT}: a detection.\\[2pt]
\textbf{Response B} \hfill verdict: \texttt{VULNERABLE}\\
cites the \texttt{malloc} result being used without a NULL check and names \textbf{CWE-476}. $\Rightarrow$ \texttt{TP\_WRONG\_DEFECT}: a lucky guess.
\end{minipage}}\\[6pt]
{\scriptsize\bfseries (b) Correct responses in the main corpus}\\[2pt]
\begin{tikzpicture}
\node[anchor=east,font=\scriptsize] at (-0.08,0.68) {correct verdict};
\fill[verdictblue] (0,0.48) rectangle (4.53,0.88);
\node[anchor=west,font=\scriptsize] at (4.58,0.68) {7{,}559};
\node[anchor=east,font=\scriptsize] at (-0.08,0.0) {correct identification};
\fill[identityorange] (0,-0.2) rectangle (2.31,0.2);
\node[anchor=west,font=\scriptsize] at (2.36,0.0) {3{,}849};
\draw[->] (0,-0.42) -- (4.9,-0.42);
\foreach \x in {0,2000,4000,6000}{
    \draw ({\x*0.0006},-0.42) -- ({\x*0.0006},-0.48) node[below,font=\tiny]{\x};
}
\node[below,font=\tiny] at (2.4,-0.78) {responses scored correct (of 14{,}525)};
\end{tikzpicture}
\caption{\textbf{Correct verdicts versus defect identification.} \textbf{(a)} Two corpus responses label the same abridged function \texttt{VULNERABLE}. We summarize their claimed defects and reproduce their CWE identifiers verbatim. Verdict-level scoring counts both as detections; only Response A identifies the labeled overflow. \textbf{(b)} Across the main corpus (14{,}525 traces from three 7--8B models on 540 C/C++ functions), 7{,}559 responses give the correct verdict for either class, but only 3{,}849 remain correct when a flag on a vulnerable function must also identify the labeled defect. Evaluation items derive from SecVulEval (attribution in Section~\ref{sec:substrate}).}
\label{fig:detection}\end{figure}
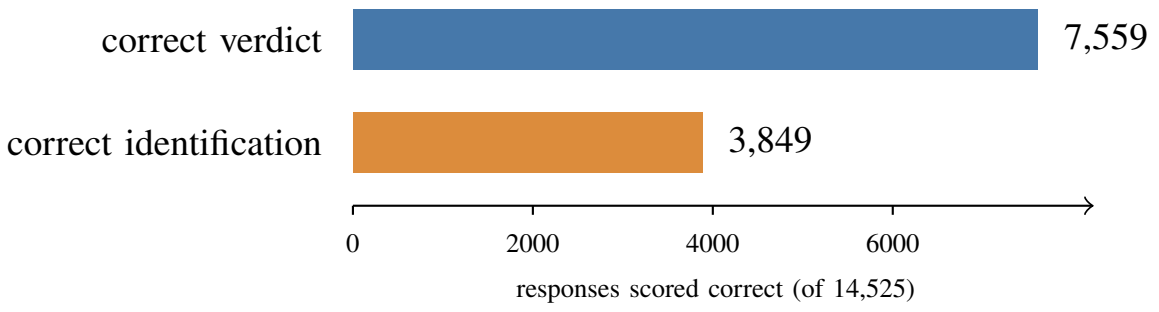

\begin{table}[t]\centering
\caption{\textbf{Response labels.} Each label starts with the verdict outcome against ground truth (TP, TN, FP, FN) and adds a qualifier. Only \texttt{TP/TN\_CORRECT} earns credit. For categorical analyses \texttt{FN\_UNREPORTED} is merged into \texttt{FN\_DISMISSED}. The released artifact uses the earlier names \texttt{CORRECT}, \texttt{WRONG\_DEFECT}, \texttt{FALSE\_POSITIVE}, \texttt{JUDGMENT}, \texttt{COVERAGE}, and \texttt{REPORTING}, in this order.}
\label{tab:labels}
\scriptsize
\setlength{\tabcolsep}{3pt}
\begin{tabularx}{\columnwidth}{@{}lllY@{}}
\toprule
label & item & verdict & what the response reports \\
\midrule
\texttt{TP/TN\_CORRECT} & vuln. & vulnerable & names the labeled CWE family (TP) \\
 & benign & safe & no finding (TN) \\
\texttt{TP\_WRONG\_DEFECT} & vuln. & vulnerable & names a CWE outside that family \\
\texttt{FP} & benign & vulnerable & any finding \\
\texttt{FN\_DISMISSED} & vuln. & safe & analyzes the vulnerable code and declares it safe \\
\texttt{FN\_OVERLOOKED} & vuln. & safe & never analyzes the vulnerable code \\
\texttt{FN\_UNREPORTED} & vuln. & safe & reasoning names the labeled defect, final verdict drops it \\
\bottomrule
\end{tabularx}
\end{table}

The core rule is that, on a vulnerable function, a response counts as a detection only when its final finding names the defect labeled for that function. On our corpus, 7{,}559 of 14{,}525 model responses give the correct verdict, but only 3{,}849 remain correct under this rule (Figure~\ref{fig:detection}b). Figure~\ref{fig:detection}a shows two responses that label the same integer-overflow function \texttt{VULNERABLE}. Only one of them identifies the overflow, yet verdict-level scoring counts both as detections.

We therefore score correct defect identification. Each response receives one of six labels (Table~\ref{tab:labels}). Each label starts with the verdict outcome against ground truth and adds a qualifier that says what the response reported. \texttt{TP/TN\_CORRECT} is the only label that earns credit: a vulnerable verdict that names the labeled defect (TP), or a safe verdict on a benign function (TN). \texttt{TP\_WRONG\_DEFECT} is a vulnerable verdict on a vulnerable function that names a different defect, which is the lucky guess of Section~\ref{sec:problem}. \texttt{FP} is a vulnerable verdict on a benign function. The remaining three labels are false negatives: the reviewer does not report the labeled defect of a vulnerable function. The qualifier records why, based on the response's reasoning. In \texttt{FN\_DISMISSED}, the response analyzes the vulnerable code and declares it safe. In \texttt{FN\_OVERLOOKED}, the response never analyzes the vulnerable code. In \texttt{FN\_UNREPORTED}, the reasoning names the labeled defect, but the final verdict drops it.

For categorical analyses, we merge \texttt{FN\_UNREPORTED} into \texttt{FN\_DISMISSED}. We validated the merged five-label scheme for reliability and use it throughout the paper. All six raw labels remain available for audit and description.

For vulnerability findings, we evaluate identification under two matching rules. Under \emph{exact} matching, the claimed CWE identifier must equal the ground-truth CWE. Under \emph{family} matching, which is broader, a claim in the same predefined CWE family is accepted. Family-level results therefore ask whether the reviewer identified the same kind of weakness, whereas exact-level results ask whether it identified the benchmark's specific label. We report both wherever defect identification is analyzed. A broad catch-all CWE earns credit against a specific ground-truth defect only if the applicable matching rule accepts the claim. Otherwise, we label the response \texttt{TP\_WRONG\_DEFECT}. We track catch-all claims separately. Ground-truth labels are frozen with the evaluation set and shared across prompts, so every within-item contrast uses the same reference label.

\textbf{Validation.} Because an automated coder assigns every label in the main corpus, we check that its labels match careful human judgment~\cite{zheng2023judging}, that this judgment is itself reproducible, and that the labeling rules carry over to prompts they were not developed on. We measure agreement with Cohen's $\kappa$~\cite{cohen-kappa}, the agreement between two raters after removing the agreement expected by chance. A value of $\kappa=1$ means perfect agreement, and $\kappa=0$ means agreement no better than chance. We use the five-label scheme for each check.
First, to test the automated coder, a human rater blind to the coder's labels coded 108 traces, 18 per coder label. The coder agrees with this rater at $\kappa=0.941$.
Second, agreement with one human could reflect that person's reading of the rules. An independent second rater therefore coded thirty anchor traces and agrees with the first at $\kappa=0.958$, with identical labels on 29 of 30.
Third, the labeling rules were developed before we saw the collected prompts. On seventy traces from the collected-prompt experiment, human coding agrees with the rules at $\kappa=0.982$.

Finally, the coder is deterministic: five of the six raw labels are assigned by fixed rules, and the remaining decision uses guided decoding at temperature zero. Re-executing the complete coding pipeline over the main corpus reproduced every row with zero label changes, additions, or losses.

\section{Study Design}\label{sec:design}
In the main experiment, three open-weight 7--8B models review each of 540 C/C++ functions under nine authored prompts, which yields the 14{,}525-trace main corpus. In the collected-prompt experiment, one model reviews a 200-function subset under the eleven collected prompts and three unpadded authored controls. Three conventional scanners review the same isolated functions, and larger models extend the main experiment. All responses are scored with the method of Section~\ref{sec:instrument}.

\subsection{Scope, fairness rules, and non-goals}\label{sec:scope}

Before running any experiment, we fixed two fairness rules (FR) for how inputs reach the tools. Rule FR-1, a parse gate for collected prompts, is described in Section~\ref{sec:stimuli}. Rule FR-2 requires the same input for every LLM reviewer and scanner: one isolated function's source, without project context, build information, or retrieval. Equal input does not mean equal knowledge. Conventional scanners keep their task-specific rules, whereas the LLM reviewers receive the prompt under test. The comparison therefore characterizes default operating points under a common input, not the maximum capability of either technology class with project context or differently configured rule sets. In particular, our scanner results are not directly comparable to published whole-project performance.

Three non-goals further bound our claims. First, this is not a capability benchmark. Absolute rates depend on the models, functions, and evaluation setting studied here. Second, this is not a persona-ranking study. We characterize how prompt configuration changes reviewer behavior rather than recommend a particular persona or prompt. Third, the deployed prompts we evaluate are \emph{shipped defaults}. Operators can replace most of them (Section~\ref{sec:problem}), so a default is not necessarily what an individual deployment runs. We also make no claim about how the undisclosed prompts of commercial products would affect our results. Failing to recover a prompt reflects the limits of our collection method and is not evidence about the prompt's content or behavior.
\subsection{Evaluation set}\label{sec:substrate}

Our evaluation set comprises 540 C/C++ functions with statement-level ground truth, drawn almost entirely ($\approx$98\%) from SecVulEval~\cite{secvuleval}.\footnote{Items derive from the SecVulEval dataset (MIT license). The released artifact includes per-item provenance, the frozen evaluation set with hashes, and the selection rule.} The set was frozen and hashed before any prompt was run. The frozen set holds 302 vulnerable functions: 238 are each paired with a non-vulnerable twin, and 64 carry a planted non-security logic bug. These 64 functions count as vulnerable but cannot earn identification credit, so identification rates are lower bounds. Every item appears under every prompt, so prompt effects are estimated within item against byte-identical code. Item difficulty and potential training-data exposure may affect absolute performance levels, but are held fixed across prompts.

The collected-prompt experiment uses a frozen 200-item subset (101 vulnerable, 99 benign), stratified by class, by source, and by difficulty (three bands with equal item counts). To quantify the effect of subsetting, we re-derived the authored-prompt results for Qwen2.5-7b on these same 200 items and compared them with its full-corpus estimates. The ordering of the authored prompts is largely preserved ($\rho=0.946$), and the largest flag-rate difference between subset and full-corpus estimates is 6.7 percentage points. All comparisons between collected and authored prompts therefore use results computed on the identical subset and metric basis.
\subsection{Stimuli}\label{sec:stimuli}

\begin{table*}[t]
\centering
\caption{\textbf{The 23 stimuli: twelve authored prompts and eleven
collected prompts.} The collected set comprises six deployed defaults
and five prompts from published sources. Full strings, provenance,
normalization, and hashes are reported in Section~\ref{sec:stimuli}, Appendix,
and the released artifact.}
\label{tab:stimuli}

\scriptsize
\setlength{\tabcolsep}{3pt}
\renewcommand{\arraystretch}{1.08}

\begin{tabularx}{\textwidth}{
    @{}
    >{\centering\arraybackslash}p{0.025\textwidth}
    >{\raggedright\arraybackslash}p{0.22\textwidth}
    Y
    >{\raggedright\arraybackslash}p{0.165\textwidth}
    @{}
}
\toprule
& \textbf{stimulus / class}
& \textbf{members / source}
& \textbf{notes} \\
\midrule

\multirow{5}{*}{\rotatebox{90}{authored}}
& control (4)
& \texttt{task\_only}, \texttt{length\_filler},
  \texttt{nonsense}, \texttt{mismatched\_identity}
& 0 or 318 chars; reference = \texttt{task\_only} \\

& identity (2)
& \texttt{generic\_expert}, \texttt{domain\_id\_only}
& 25 or 318 chars \\

& procedure (2)
& \texttt{procedure\_only}, \texttt{id\_plus\_procedure}
& 318 or 401 chars \\

& disposition (1)
& \texttt{dispositional}
& 318 chars \\

& Unpadded controls (3)
& \texttt{tool\_persona}, \texttt{nonsense\_device},
  \texttt{debiasing\_persona}
& unpadded additions (disclosed) \\

\midrule

\multirow{2}{*}{\rotatebox{90}{collected}}
& deployed defaults (6)
& \texttt{ai-codereviewer}, \texttt{pr-agent},
  \texttt{ChatGPT-CodeReview}, \texttt{genai-code-review},
  \texttt{bedrock-pr-reviewer}, \texttt{llm-security-scanner}
& 4/6 operator-replaceable \\

& published in papers (4) + practitioner guidance (1)
& \texttt{lit:Khare}, \texttt{lit:Lumu-practitioner},
  \texttt{lit:Shahriar-defense}, \texttt{lit:Shahriar-system},
  \texttt{lit:Yin}
& verbatim from source \\

\bottomrule
\end{tabularx}
\end{table*}

\begin{table}[t]
\centering
\begin{tabular}{@{}lr@{}}
\toprule
Frame outcome & Count \\
\midrule
Candidate tools examined & 22 \\
\quad yielded a persona-bearing prompt & 6 deployed \\
\quad no prompt recoverable by the method & 12 \\
\quad out of scope (not an LLM code reviewer) & 4 \\
Additional prompts from papers \& practitioner guidance & 5 \\
Commercial products examined/publishing a prompt & 5 / 0 \\
Deployed defaults operator-replaceable & 4 of 6 \\
\bottomrule
\end{tabular}
\vspace{4pt}
\caption{\textbf{Collection outcomes for 22 candidate tools and five additional published prompts.} The six recovered tool prompts, twelve unsuccessful recoveries, and four non-LLM tools partition the 22 candidates. The five prompts from papers and practitioner guidance are additional. These descriptive counts do not estimate prompt prevalence. The append-only collection log, including dead ends and access dates, ships with the released artifact.}
\label{tab:frame}
\end{table}

Our 23 stimuli are divided into two groups (Table~\ref{tab:stimuli}). Twelve authored prompts vary prompt components under our control, and eleven collected prompts test whether the operating-point effect extends to prompts written for deployed tools and publications. The authored prompts vary identity (persona), review procedure, and disposition, with matched controls. To isolate prompt content from length as a potential confound, we normalized conditions against \texttt{procedure\_only}, whose four-step technical procedure measures exactly 318 characters. Six of the nine main-corpus prompts are exactly 318 characters long (Table~\ref{tab:authored-strings}). The baseline \texttt{task\_only} has no persona string, and \texttt{generic\_expert} has 25 characters. The prompt \texttt{id\_plus\_procedure} has 401 characters: the 318-character procedure plus an 83-character identity clause.

To achieve length parity without altering each condition's core phrasing, five shorter prompts were padded with a shared filler tail and hard-truncated at character 318, causing some strings in Table~\ref{tab:authored-strings} to terminate mid-sentence.
However, the shared text is not semantically neutral: it contains procedural and dispositional instructions. We therefore do not interpret padded-versus-unpadded differences as a length-only effect.\footnote{The released artifact documents this issue. For the same reason, we do not interpret the rank of \texttt{length\_filler} or any contrast that assumes the padding is neutral. The matched contrast C3 (Table~\ref{tab:contrasts}) compares \texttt{id\_plus\_procedure} with \texttt{procedure\_only}. This contrast is unaffected because its two prompts differ only by the identity clause and do not rely on the shared padding text.}

For the collected-prompt experiment, we added three unpadded authored controls at their natural lengths.

We collected the eleven prompts verbatim under a frame that closed on a fixed date, before any collected-prompt result was observed. The frame examined 22 candidate tools, of which six yielded deployed prompts. Five additional prompts were collected from papers and practitioner guidance (Table~\ref{tab:frame}). We treat these as two provenance groups and do not use them to estimate how common prompts like these are. Six deployed prompts cannot show what deployed systems typically use, and a frame that we built by searching is not a probability sample. We claim only that real prompts of this kind exist, and we measure the range of operating points they induce on identical inputs.

We run collected prompts verbatim and normalize a prompt only if it fails a pre-specified parse gate (rule FR-1). The gate requires a parse success rate of at least 95\% for the verbatim form. One of the eleven prompts falls below this rate, and we record its original and normalized strings together with both parse rates. Tables~\ref{tab:authored-strings} and~\ref{tab:collected-strings} in Appendix reproduce the authored and collected strings as run. The released artifact also records their sources, access dates, normalization decisions, and SHA-256 hashes, together with the collection-frame outcomes.
\subsection{Conventional-scanner comparators}\label{sec:comparators}

We include conventional scanners to test whether the gap between flagging code and identifying the labeled defect is specific to LLM reviewers. We evaluate three conventional static-analysis scanners (\texttt{flawfinder} 2.0.20, \texttt{cppcheck} 2.19.0, and \texttt{semgrep} 1.172.0) under the same FR-2 isolated-function inputs used for the LLM reviewers. We pin versions because scanner outputs are version-sensitive. For example, \texttt{cppcheck} changes by approximately 1.3 percentage points between versions 2.13 and 2.19 on our evaluation set. We run \texttt{semgrep} without signing in, which is its freely accessible configuration in our environment. This configuration provides approximately two open C rules, and 51 additional rules require an account.

All three scanners are evaluated at deployment defaults rather than tuned for our evaluation set, a choice fixed before examining their results. Under FR-2 (Section~\ref{sec:scope}), they retain their built-in rule sets. Scanner versions, configurations, and invocation parameters are recorded in the released artifact.\subsection{Execution and measurement}\label{sec:execution}

\begin{table}[t]
\centering
\scriptsize
\begin{tabular}{@{}lp{0.68\linewidth}@{}}
\toprule
Main corpus & Qwen2.5-7b, Llama-3.1-8b, Olmo-2-7b (instruct) \\
Larger models & Llama-3.3-70B-Instruct, Gemma-4-26b-a4b-it (FP8) \\
Screen & Deepseek-coder-v2-lite, Qwen3.6-27b-inst, Gemma-4-31b-it, Qwen2.5-coder-32b, Glm-4.5-air-fp8, Mistral-large-2407 \\
Collected prompts & Qwen2.5-7b (single model) \\
Serving & vLLM 0.21.0, 2$\times$H100, temperature 0, per-item seeds \\
Context window & \texttt{max\_model\_len} 8192 (inherited corpus: 4096) \\
Scanners & flawfinder 2.0.20, cppcheck 2.19.0, semgrep 1.172.0 \\
Inference & GEE (statsmodels 0.14.6), Holm over the four pre-specified tests \\
Evaluation set & 540 items frozen and hashed before any prompt was run \\
Commercial models &Claude-sonnet-5, Gpt-5-mini (hosted API, August 2026; output limits 8{,}192 and 4{,}096 tokens; collected strings as in Table~\ref{tab:collected-strings} except \texttt{ai-codereviewer}, run in verbatim form; Section~\ref{sec:commercial}) \\
\bottomrule
\end{tabular}
\vspace{4pt}
\caption{\textbf{The frozen configuration.} Consolidates the versions and serving parameters stated in Sections~\ref{sec:comparators} and \ref{sec:execution}. The measurement code is frozen, whereas the serving layer is adjustable. The serving rows apply to the open-weight models. Full configuration files ship with the released artifact.}
\label{tab:config}
\end{table}

We froze the evaluation set, prompts, labeling rules, and coder before any prompt was run and left only the serving layer adjustable. Our evaluation repeatedly measures the same items rather than training a model, so it needs no train/test split and instead controls input drift directly. For each item, the user-visible code stimulus is hashed, and the pipeline aborts if it differs across prompts, enforcing byte-identical code inputs. Every item must appear under every applicable prompt, so a missing manifest entry raises an error rather than invoking a fallback. Human reliability coding is performed blind to the automated coder's assignments.

The evaluated models are served with vLLM~\cite{vllm} at temperature zero with per-item seeds. The complete serving configuration is reported in Table~\ref{tab:config}. While preparing the collected-prompt experiment, we identified a context-window setting that could have caused longer prompts to fail disproportionately. We increased the serving context window before that experiment was run, without changing the item set, prompts, output contract, or measurement code. The resulting run completed with no dropped calls (0 of 2{,}800).

Statistical procedures follow the claim type. For the pre-specified contrasts, we report generalized estimating equation (GEE) estimates~\cite{liang1986gee}. We cluster by item, use an exchangeable working correlation, and include model as a fixed effect. The $p$-values of the primary tests are Holm-corrected~\cite{holm-1979}. We report Wilson intervals for proportions and retain denominators for descriptive results. We label single-stimulus observations exploratory.

Finally, we preserve two provenance corrections discovered during analysis. First, the received coding manifest misdescribed the run that produced the main corpus. We retain the original manifest and provide a correction record. We report the labels produced by re-executing the coder over the main corpus.

Second, we exclude a previously recorded interaction statistic because we could not regenerate that statistic from the preserved data and analysis variants. We report a reproducible re-derived statistic ($\chi^2=705.6$, df $=12$, with the manipulation classes of Table~\ref{tab:stimuli}). Table~\ref{tab:contrasts} specifies how the re-derived statistic is constructed. Both correction trails are included in the released artifact.
\subsection{Commercial-model runs}\label{sec:commercial}

We evaluated two commercial models, \texttt{Claude-sonnet-5} and \texttt{Gpt-5-mini}, through a hosted API in August 2026. These models reviewed their own set of 540 SecVulEval functions, drawn as 270 twin pairs. Under the nine authored prompts, this set yields 9{,}720 traces with none dropped. Under the fourteen collected-prompt stimuli, a 200-item subset of the set yields 5{,}598 usable traces. These commercial models accept no temperature setting through their API, and we used their current snapshots. The responses of both models are scored by a separate implementation of the labeling rules of Section~\ref{sec:instrument}. We therefore compare patterns within each model rather than absolute rates across evaluation sets.

\section{Results}\label{sec:results}

\begin{table*}[t]\centering
\caption{\textbf{Flag rate and defect identification of three scanners and nine authored prompts on the same 540 isolated C/C++ functions.} All tools analyze the same 540 C/C++ functions, one isolated function per input, at deployment defaults and without project context. The input is identical across tools; their task knowledge differs. Flag rate is the percentage of vulnerable items flagged. \emph{Identification} is the percentage of vulnerable items whose finding names the ground-truth CWE family. Under the stricter exact-CWE rule, the pooled LLM rate is 7.4\%, flawfinder 10.1\%, and cppcheck and semgrep remain 0.0\%. Rates are comparable across rows. LLM rows pool three 7-8B open-weight models, 1{,}630-1{,}618 labeled traces per row (55 of 14{,}580 traces were unusable); each scanner row contains 540 items. FPR is the percentage of non-vulnerable twins flagged. MISS is the percentage of vulnerable items left unflagged. semgrep runs signed-out ($\sim$2 OSS C rules; 51 account-gated). Rows sorted by flag rate. SAST rows are static application security testing scanners.}
\label{tab:head-to-head}
\small
\begin{tabular}{llrrrr}
\toprule
 & tool / prompt & flag rate & identification (family) & FPR & MISS \\
\midrule
SAST & semgrep & 3.6\% & 0.0\% & 3.8\% & 96.4\% \\
LLM & \texttt{length\_filler} & 31.7\% & 21.3\% & 26.3\% & 68.3\% \\
SAST & flawfinder & 32.8\% & 18.2\% & 30.3\% & 67.2\% \\
LLM & \texttt{mismatched\_identity} & 46.6\% & 21.8\% & 43.1\% & 53.4\% \\
LLM & \texttt{nonsense} & 48.5\% & 22.8\% & 47.1\% & 51.5\% \\
LLM & \texttt{domain\_id\_only} & 53.7\% & 20.2\% & 50.6\% & 46.3\% \\
LLM & \texttt{generic\_expert} & 57.8\% & 20.9\% & 56.3\% & 42.2\% \\
LLM & \texttt{task\_only} & 60.7\% & 19.3\% & 58.6\% & 39.3\% \\
LLM & \texttt{dispositional} & 68.0\% & 20.7\% & 70.1\% & 32.0\% \\
SAST & cppcheck & 69.9\% & 0.0\% & 72.3\% & 30.1\% \\
LLM & \texttt{procedure\_only} & 76.0\% & 19.6\% & 72.5\% & 24.0\% \\
LLM & \texttt{id\_plus\_procedure} & 76.1\% & 21.0\% & 70.9\% & 23.9\% \\
\bottomrule
\end{tabular}
\end{table*}

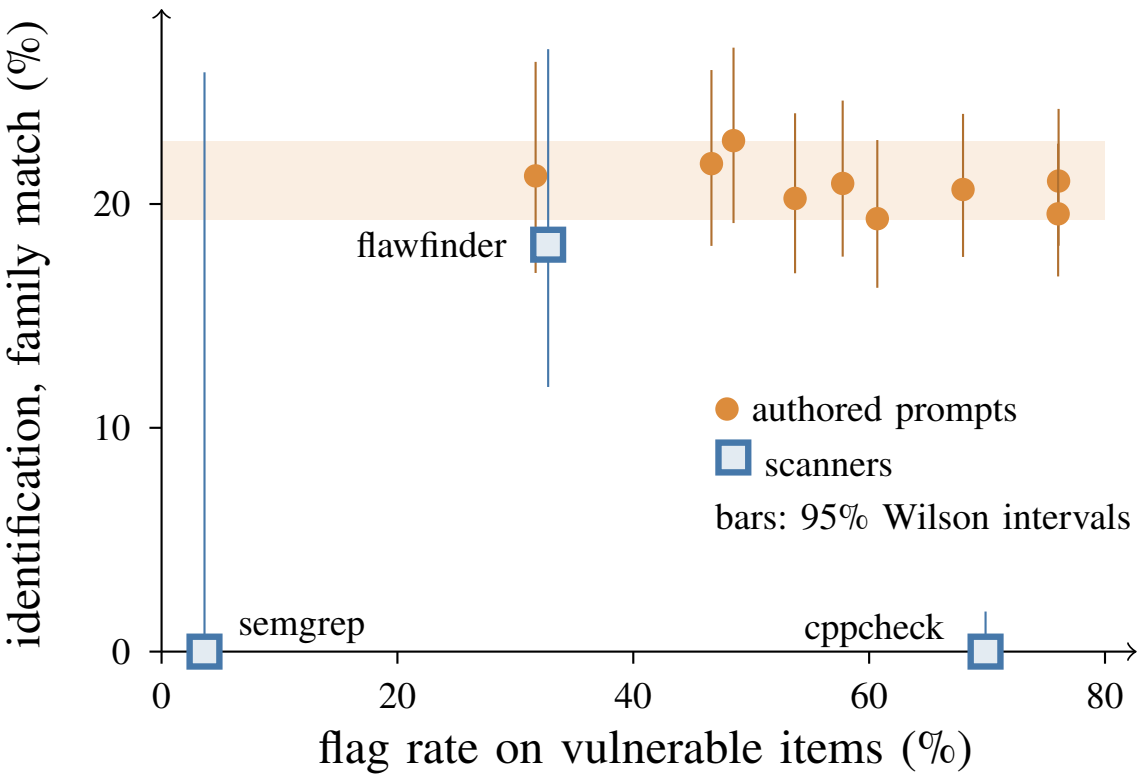
\begin{figure}[t]
\centering
\begin{tikzpicture}[scale=1.0]

\definecolor{llmorange}{RGB}{220,140,60}
\definecolor{scannerblue}{RGB}{70,120,170}

\fill[llmorange!15] (0,2.856) rectangle (6.24,3.374);

\draw[->] (0,0) -- (6.45,0);
\node[below,font=\small] at (3.2,-0.40)
    {flag rate on vulnerable items (\%)};

\draw[->] (0,0) -- (0,4.25);
\node[rotate=90,font=\small] at (-0.88,2.1)
    {identification, family match (\%)};

\draw (0.000,0)--(0.000,-0.08)
    node[below,font=\scriptsize] {0};
\draw (1.560,0)--(1.560,-0.08)
    node[below,font=\scriptsize] {20};
\draw (3.120,0)--(3.120,-0.08)
    node[below,font=\scriptsize] {40};
\draw (4.680,0)--(4.680,-0.08)
    node[below,font=\scriptsize] {60};
\draw (6.240,0)--(6.240,-0.08)
    node[below,font=\scriptsize] {80};
\draw (0,0.000)--(-0.08,0.000)
    node[left,font=\scriptsize] {0};
\draw (0,1.480)--(-0.08,1.480)
    node[left,font=\scriptsize] {10};
\draw (0,2.960)--(-0.08,2.960)
    node[left,font=\scriptsize] {20};

\draw[llmorange!80!black,thin] (5.301,2.610) -- (5.301,3.556);
\fill[llmorange] (5.301,3.056) circle (2.2pt);
\draw[llmorange!80!black,thin] (4.190,2.502) -- (4.190,3.560);
\fill[llmorange] (4.190,2.997) circle (2.2pt);
\draw[llmorange!80!black,thin] (4.505,2.612) -- (4.505,3.644);
\fill[llmorange] (4.505,3.096) circle (2.2pt);
\draw[llmorange!80!black,thin] (5.933,2.684) -- (5.933,3.589);
\fill[llmorange] (5.933,3.112) circle (2.2pt);
\draw[llmorange!80!black,thin] (2.474,2.504) -- (2.474,3.900);
\fill[llmorange] (2.474,3.146) circle (2.2pt);
\draw[llmorange!80!black,thin] (3.637,2.683) -- (3.637,3.846);
\fill[llmorange] (3.637,3.227) circle (2.2pt);
\draw[llmorange!80!black,thin] (3.783,2.834) -- (3.783,3.994);
\fill[llmorange] (3.783,3.379) circle (2.2pt);
\draw[llmorange!80!black,thin] (5.930,2.481) -- (5.930,3.359);
\fill[llmorange] (5.930,2.895) circle (2.2pt);
\draw[llmorange!80!black,thin] (4.734,2.406) -- (4.734,3.383);
\fill[llmorange] (4.734,2.863) circle (2.2pt);

\draw[scannerblue,thin] (0.284,0.000) -- (0.284,3.831);
\draw[scannerblue,very thick,fill=scannerblue!15]
    (0.284,0.000) ++(-2.8pt,-2.8pt)
    rectangle ++(5.6pt,5.6pt);
\node[font=\scriptsize,anchor=west] at (0.384,0.14) {semgrep};
\draw[scannerblue,thin] (2.557,1.750) -- (2.557,3.984);
\draw[scannerblue,very thick,fill=scannerblue!15]
    (2.557,2.691) ++(-2.8pt,-2.8pt)
    rectangle ++(5.6pt,5.6pt);
\node[font=\scriptsize,left] at (2.407,2.691) {flawfinder};
\draw[scannerblue,thin] (5.450,0.000) -- (5.450,0.265);
\draw[scannerblue,very thick,fill=scannerblue!15]
    (5.450,0.000) ++(-2.8pt,-2.8pt)
    rectangle ++(5.6pt,5.6pt);
\node[font=\scriptsize,anchor=east] at (5.300,0.14) {cppcheck};

\node[
    font=\scriptsize,
    anchor=west,
    align=left,
    fill=white,
    inner sep=3pt
] at (3.55,1.25) {
    \tikz\fill[llmorange] (0,0) circle (2.2pt);~authored prompts\\[2pt]
    \tikz\draw[scannerblue,very thick,fill=scannerblue!15] (0,0) rectangle (5.6pt,5.6pt);~scanners\\[2pt]
    bars: 95\% Wilson intervals
};

\end{tikzpicture}

\caption{\textbf{Flag rate alone does not establish defect detection.}
Flag rate on vulnerable items ($x$) versus defect identification
($y$, the share of flagged vulnerable items whose finding names the
ground-truth CWE family) on the same 540-function evaluation set.
Circles denote nine authored prompts (pooled across three 7--8B models),
and squares denote conventional scanners at deployment defaults.
Bars show 95\% Wilson intervals over each configuration's flagged vulnerable items (11 for \texttt{semgrep}).
The shaded band marks the LLM family-identification range
(19.3--22.8\%). Under this isolated-function
evaluation, \texttt{cppcheck} has the highest scanner flag rate
(69.9\%) while identifying none of the labeled defect families.
Scanner flag rates span 19$\times$, compared with 2.4$\times$
across the authored prompts.}

\label{fig:flagged-vs-identity}
\end{figure}

\subsection{Flagged is not found}\label{sec:metric}

This subsection answers RQ1 by testing whether a high flag rate implies that the labeled defect was found. Table~\ref{tab:head-to-head} compares the three SAST scanners of Section~\ref{sec:comparators} (rows marked SAST) with the LLM reviewers under the nine authored prompts (rows marked LLM). Under the FR-2 fairness rule (Section~\ref{sec:scope}), every configuration receives the same C/C++ functions, one isolated function per input, and the scanners run at deployment defaults. The input is identical across tools, but their task knowledge differs.

Flag rate does not imply defect identification. In flag rate alone, scanner and LLM configurations overlap substantially (Figure~\ref{fig:flagged-vs-identity}). The scanners flag 3.6\% (\texttt{semgrep}), 32.8\% (\texttt{flawfinder}), and 69.9\% (\texttt{cppcheck}) of vulnerable items, a roughly $19\times$ range. The nine authored prompts span 31.7--76.1\%, or $2.4\times$, and interleave with the scanner operating points. Thus, configurations with similar vulnerable-item flag rates can arise from either technology class.

Defect identification separates configurations that flag at similar rates. Under family matching, the pooled authored prompts identify the labeled CWE family in 19.3--22.8\% of the vulnerable items they flag. Under exact-CWE matching, the pooled rate is 7.4\%. Of the family-credited matches, 54.1\% use the catch-all identifiers CWE-119 or CWE-20. The scanners differ sharply in defect identification. Their identification rates are 18.2\% for \texttt{flawfinder} (of the vulnerable items it flags) and 0.0\% for \texttt{cppcheck} and \texttt{semgrep} under both family and exact matching. A verdict-level metric records the 69.9\% flag rate of \texttt{cppcheck} but cannot express its 0.0\% defect identification.

Scoring defect identification does not favor the LLMs. Scanner findings carry rule-associated CWE identifiers by construction, whereas an LLM receives identification credit only when its generated finding identifies the labeled defect. LLM defect identification could improve with additional task knowledge, such as few-shot demonstrations, an explicit CWE list, or retrieval. Such additions, however, lie outside our deployment-default comparison.

A scanner rule can cover a CWE family without producing a finding on a labeled item. Missing rules alone do not explain the zero identification rate of \texttt{cppcheck}. Its rule catalog covers 74.4\% of the ground-truth CWE families in our evaluation set (46.2\% under exact matching). Yet in a positive-control check on 40 items whose weakness class lies in the scanners' declared rule sets, only 2 (5\%) drew a matching detection. Most observed findings instead arise from generic style or portability checks.

LLM verdicts show the complementary failure mode. Of the 4{,}680 pooled LLM responses that flag a vulnerable item, 20.7\% identify the labeled CWE family, while 79.3\% identify a different defect. The latter, like Response~B in Figure~\ref{fig:detection}a, gives the correct vulnerability verdict for the wrong defect, and binary scoring still credits them as detections. The commercial models show the same gap between correct verdicts and detections. Requiring defect identification cuts the correct responses of \texttt{Claude-sonnet-5} from 2{,}640 to 1{,}733 of 4{,}860. The correct responses of \texttt{Gpt-5-mini} fall from 2{,}485 to 844.

In answer to RQ1, verdict-level evaluation does not distinguish defect identification from unrelated alerts, and the failure appears in both technology classes. Because scoring defect identification separates alert propensity from defect identification, we can next ask whether prompt configuration changes how often a reviewer alerts, which defects it identifies, or both.
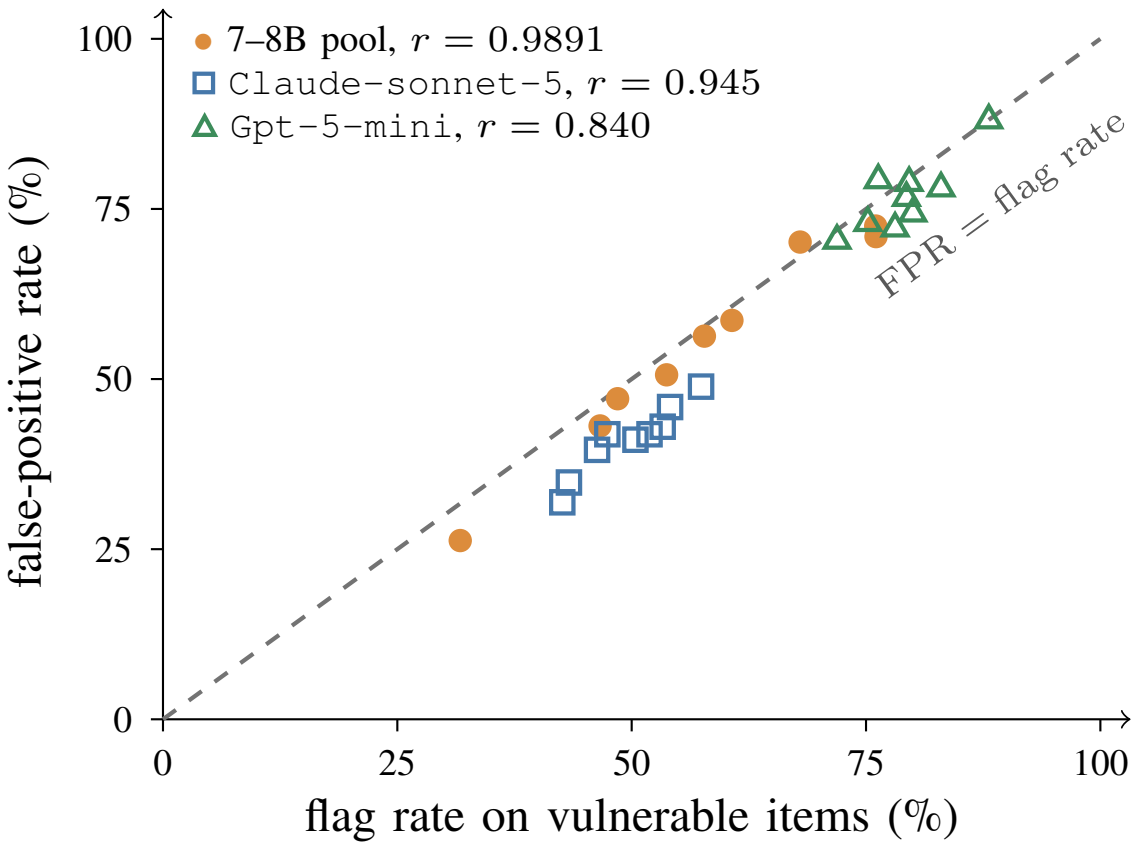
\begin{figure}[t]
\centering
\begin{tikzpicture}

\definecolor{llmorange}{RGB}{220,140,60}
\definecolor{corpusblue}{RGB}{70,120,170}
\definecolor{gptgreen}{RGB}{60,140,90}

\draw[->] (0,0) -- (6.4,0);
\node[below,font=\small] at (3.1,-0.40)
    {flag rate on vulnerable items (\%)};

\draw[->] (0,0) -- (0,4.70);
\node[rotate=90,font=\small] at (-0.88,2.30)
    {false-positive rate (\%)};

\draw (0.0,0)--(0.0,-0.08)
    node[below,font=\scriptsize] {0};
\draw (1.55,0)--(1.55,-0.08)
    node[below,font=\scriptsize] {25};
\draw (3.1,0)--(3.1,-0.08)
    node[below,font=\scriptsize] {50};
\draw (4.65,0)--(4.65,-0.08)
    node[below,font=\scriptsize] {75};
\draw (6.2,0)--(6.2,-0.08)
    node[below,font=\scriptsize] {100};

\draw (0,0.0)--(-0.08,0.0)
    node[left,font=\scriptsize] {0};
\draw (0,1.125)--(-0.08,1.125)
    node[left,font=\scriptsize] {25};
\draw (0,2.25)--(-0.08,2.25)
    node[left,font=\scriptsize] {50};
\draw (0,3.375)--(-0.08,3.375)
    node[left,font=\scriptsize] {75};
\draw (0,4.5)--(-0.08,4.5)
    node[left,font=\scriptsize] {100};

\draw[dashed,black!55,thick]
    (0,0) -- (6.2,4.5);

\node[
    font=\scriptsize,
    rotate=36,
    black!65
] at (5.55,3.40)
    {$\mathrm{FPR}=\mathrm{flag~rate}$};

\fill[llmorange] (4.716,3.192) circle (2.2pt);
\fill[llmorange] (4.714,3.262) circle (2.2pt);
\fill[llmorange] (4.214,3.156) circle (2.2pt);
\fill[llmorange] (3.763,2.638) circle (2.2pt);
\fill[llmorange] (3.581,2.534) circle (2.2pt);
\fill[llmorange] (3.331,2.278) circle (2.2pt);
\fill[llmorange] (3.007,2.120) circle (2.2pt);
\fill[llmorange] (2.891,1.940) circle (2.2pt);
\fill[llmorange] (1.966,1.182) circle (2.2pt);

\draw[corpusblue,thick] (2.641,1.435) ++(-2.1pt,-2.1pt) rectangle ++(4.2pt,4.2pt);
\draw[corpusblue,thick] (2.685,1.566) ++(-2.1pt,-2.1pt) rectangle ++(4.2pt,4.2pt);
\draw[corpusblue,thick] (3.559,2.200) ++(-2.1pt,-2.1pt) rectangle ++(4.2pt,4.2pt);
\draw[corpusblue,thick] (3.305,1.935) ++(-2.1pt,-2.1pt) rectangle ++(4.2pt,4.2pt);
\draw[corpusblue,thick] (2.871,1.782) ++(-2.1pt,-2.1pt) rectangle ++(4.2pt,4.2pt);
\draw[corpusblue,thick] (3.218,1.885) ++(-2.1pt,-2.1pt) rectangle ++(4.2pt,4.2pt);
\draw[corpusblue,thick] (3.125,1.849) ++(-2.1pt,-2.1pt) rectangle ++(4.2pt,4.2pt);
\draw[corpusblue,thick] (3.354,2.065) ++(-2.1pt,-2.1pt) rectangle ++(4.2pt,4.2pt);
\draw[corpusblue,thick] (2.939,1.885) ++(-2.1pt,-2.1pt) rectangle ++(4.2pt,4.2pt);
\draw[gptgreen,thick] (4.458,3.168) ++(0,2.6pt) -- ++(-2.3pt,-4pt) -- ++(4.6pt,0) -- cycle;
\draw[gptgreen,thick] (4.842,3.249) ++(0,2.6pt) -- ++(-2.3pt,-4pt) -- ++(4.6pt,0) -- cycle;
\draw[gptgreen,thick] (5.462,3.964) ++(0,2.6pt) -- ++(-2.3pt,-4pt) -- ++(4.6pt,0) -- cycle;
\draw[gptgreen,thick] (4.917,3.451) ++(0,2.6pt) -- ++(-2.3pt,-4pt) -- ++(4.6pt,0) -- cycle;
\draw[gptgreen,thick] (4.731,3.568) ++(0,2.6pt) -- ++(-2.3pt,-4pt) -- ++(4.6pt,0) -- cycle;
\draw[gptgreen,thick] (4.662,3.285) ++(0,2.6pt) -- ++(-2.3pt,-4pt) -- ++(4.6pt,0) -- cycle;
\draw[gptgreen,thick] (4.935,3.550) ++(0,2.6pt) -- ++(-2.3pt,-4pt) -- ++(4.6pt,0) -- cycle;
\draw[gptgreen,thick] (5.146,3.514) ++(0,2.6pt) -- ++(-2.3pt,-4pt) -- ++(4.6pt,0) -- cycle;
\draw[gptgreen,thick] (4.960,3.348) ++(0,2.6pt) -- ++(-2.3pt,-4pt) -- ++(4.6pt,0) -- cycle;

\node[
    font=\scriptsize,
    align=left,
    anchor=north west,
    fill=white,
    inner sep=2.5pt
] at (0.10,4.68) {
    {\color{llmorange}$\bullet$} 7--8B pool, $r=0.9891$\\
    \tikz[baseline=-0.1ex]\draw[corpusblue, thick] (0,0) rectangle (1.1ex,1.1ex); \texttt{Claude-sonnet-5}, $r=0.945$\\
    \tikz[baseline=-0.1ex]\draw[gptgreen, thick] (0,0) -- (1.2ex,0) -- (0.6ex,1.1ex) -- cycle; \texttt{Gpt-5-mini}, $r=0.840$
};

\end{tikzpicture}

\caption{\textbf{Operating points of the nine authored prompts.}
Flag rate on vulnerable items ($x$) versus false-positive rate on their
non-vulnerable twins ($y$) for the nine authored prompts in the
pooled 7--8B corpus ($n=14{,}525$ traces, circles) and in two commercial
models on an independently drawn 540-item set (4{,}860 traces each;
squares and triangles). The dashed line marks $\mathrm{FPR}=\mathrm{flag~rate}$, corresponding to zero verdict-level discrimination.}

\label{fig:operating-point}
\end{figure}

\begin{table}[t]\centering
\caption{\textbf{Pre-specified contrasts between authored prompts on the main corpus ($n=14{,}525$ traces).} Each row tests whether one prompt component changes the odds of the listed response label. An odds ratio (OR) below 1 means the component makes that label less likely, and above 1 more likely. Estimates come from the GEE model of Section~\ref{sec:execution}; $p$-values of C1--C3 are Holm-corrected. The last row tests whether the mix of the five response labels differs across the four prompt classes (control, identity, procedure, disposition).}
\label{tab:contrasts}
\footnotesize
\setlength{\tabcolsep}{3pt}
\begin{tabularx}{\columnwidth}{@{}Ylll@{}}
\toprule
contrast & label & estimate & $p$ \\
\midrule
C1: procedure & \texttt{FN\_DISMISSED} & OR 0.475 & $3.4\mathrm{e}{-17}$ \\
C2: adv.\ stance & \texttt{FP} & OR 1.29 & $1.2\mathrm{e}{-07}$ \\
C3: identity (matched) & \texttt{TP/TN\_CORRECT} & not detected & $0.221$ \\
\midrule
class $\times$ label & all five & $\chi^2{=}705.6$, df 12 & $1.1\mathrm{e}{-142}$ \\
\bottomrule
\end{tabularx}
\end{table}

\subsection{Effects of authored prompts}\label{sec:knob}

With correct defect identification measurable, the main corpus shows what the authored prompts change. The nine prompts span identity, procedure, disposition, and matched controls. Across them, the percentage of vulnerable functions that receive any alert ranges from 31.7\% to 76.1\%. In contrast, the final finding identifies the labeled CWE family in 19.3--22.8\% of flagged vulnerable functions, a 3.5-percentage-point band. Thus, within this corpus and under the broader family-matching rule, prompt configuration moves alert propensity much more than measured defect identification.

Varying the prompt primarily shifts the model’s operating point between conservative and aggressive reporting, without enhancing its underlying discriminative ability. Figure~\ref{fig:operating-point} plots vulnerable-item flag rate against false-positive rate for each prompt. These two rates move together closely ($r=0.989$, $p=4.3\times10^{-7}$). For example, \texttt{task\_only} flags 60.7\% of vulnerable items while producing a 58.6\% false-positive rate. Similarly, verdict-level precision remains within 55.2--60.5\% across all nine prompts (panel (A) of Table~\ref{tab:operating-points}). Youden's $J$~\cite{youden-1950}, computed from binary verdicts as true-positive rate minus false-positive rate, averages 0.026 and ranges from $-0.022$ to $+0.054$. This pattern is consistent with movement in the reviewer's operating point rather than improved verdict-level discrimination.

\textbf{Procedure (C1).} Three pre-specified contrasts separate which prompt components drive this movement (Table~\ref{tab:contrasts}).\footnote{GEE coefficients are $\beta=-0.744$ for C1 and $\beta=+0.253$ for C2 (statsmodels 0.14.6). An earlier mixed-effects fit gave larger magnitudes with identical signs and conclusions. The label-mix test is a Pearson $\chi^2$ on manipulation class $\times$ response label, using five labels after merging \texttt{FN\_UNREPORTED} into \texttt{FN\_DISMISSED}.} Procedural instructions reduce the odds of an \texttt{FN\_DISMISSED} response, which analyzes the vulnerable code but declares it safe, by roughly half relative to \texttt{task\_only} (odds ratio OR $=0.475$, $p=3.4\times10^{-17}$). Adjusting for response length shrinks the estimated procedure coefficient by only 4.7\%. This small change is consistent with the procedure changing how the model examines the code rather than merely eliciting a longer examination.

\textbf{Disposition (C2).} A suspicious disposition (``assume the code is hostile'') increases false-positive odds by 29\% (OR $=1.29$, $p=1.2\times10^{-7}$). More broadly, the distribution of responses across labels varies strongly with the type of prompt manipulation (manipulation class $\times$ label, $\chi^2=705.6$, df $=12$).

\begin{figure}[t]
\centering
\begin{tikzpicture}

\definecolor{identityorange}{RGB}{220,140,60}
\definecolor{toolblue}{RGB}{70,120,170}

\node[font=\scriptsize\bfseries,anchor=west]
    at (-1.95,1.18) {(A) matched pair, main corpus};

\draw[dashed,black!55,thick]
    (0,-1.02) -- (0,0.92);

\foreach \x in {-4,-2,0,2,4}{
    \draw (\x*0.16,-1.02) -- (\x*0.16,-1.09)
    node[below,font=\scriptsize] {\x};
}

\node[below,font=\scriptsize]
    at (0,-1.36) {pp difference};

\draw[identityorange,line width=1.3pt]
    (-0.132,0.74) -- (0.572,0.74);
\fill[identityorange] (0.220,0.74) circle (1.9pt);
\node[anchor=east,font=\scriptsize]
    at (-0.82,0.74) {\texttt{TP/TN\_CORRECT}};

\draw[identityorange,line width=1.3pt]
    (-0.389,0.40) -- (0.209,0.40);
\fill[identityorange] (-0.090,0.40) circle (1.9pt);
\node[anchor=east,font=\scriptsize]
    at (-0.82,0.40) {\texttt{TP\_WRONG\_DEFECT}};

\draw[identityorange,line width=1.3pt]
    (-0.403,0.06) -- (0.163,0.06);
\fill[identityorange] (-0.120,0.06) circle (1.9pt);
\node[anchor=east,font=\scriptsize]
    at (-0.82,0.06) {\texttt{FP}};

\draw[identityorange,line width=1.3pt]
    (-0.001,-0.28) -- (0.502,-0.28);
\fill[identityorange] (0.250,-0.28) circle (1.9pt);
\node[anchor=east,font=\scriptsize]
    at (-0.82,-0.28) {\texttt{FN\_DISMISSED}};

\draw[identityorange,line width=1.3pt]
    (-0.437,-0.62) -- (-0.083,-0.62);
\fill[identityorange] (-0.260,-0.62) circle (1.9pt);
\node[anchor=east,font=\scriptsize]
    at (-0.82,-0.62) {\texttt{FN\_OVERLOOKED}};

\begin{scope}[xshift=2.95cm]

\node[font=\scriptsize\bfseries,anchor=west]
    at (-0.38,1.18) {(B) unpadded controls};

\draw[->]
    (0,-1.02) -- (1.75,-1.02);

\foreach \x in {40,50,60}{
    \draw ({(\x-35)*0.065},-1.02)
       -- ({(\x-35)*0.065},-1.09)
    node[below,font=\scriptsize] {\x};
}

\node[below,font=\scriptsize]
    at (0.90,-1.36) {items flagged (\%)};

\draw[identityorange,line width=1.3pt]
    (0.402,0.43) -- (1.293,0.43);
\fill[identityorange]
    (0.845,0.43) circle (2.0pt);

\node[
    anchor=west,
    font=\scriptsize,
    text=identityorange
] at (0.22,0.76)
    {\textit{toaster} 48.0};

\draw[toolblue,line width=1.3pt]
    (0.275,-0.35) -- (1.165,-0.35);
\fill[toolblue]
    (0.715,-0.35) circle (2.0pt);

\node[
    anchor=west,
    font=\scriptsize,
    text=toolblue
] at (0.22,-0.02)
    {\textit{tool} 46.0};

\end{scope}

\end{tikzpicture}

\caption{\textbf{Identity wording produces little detectable change.}
\textbf{(A)} Matched contrast in the main corpus: adding the identity clause to an
otherwise identical procedure (\texttt{id\_plus\_procedure} minus \texttt{procedure\_only}).
Points show per-label percentage-point differences over 1{,}599 item--model pairs
(540 items, three 7--8B models). Lines show unadjusted 95\% paired McNemar intervals.
Only \texttt{FN\_OVERLOOKED} excludes zero ($-1.6$\,pp); the pre-specified
C3 outcome, \texttt{TP/TN\_CORRECT}, does not.
\textbf{(B)} Unpadded controls on the 200-item subset. A nonsense identity
(``you are a toaster'') flags 48.0\% of items, compared with 46.0\% for a
task-styled tool identity. Lines show 95\% Wilson intervals.}

\label{fig:costume}
\end{figure}
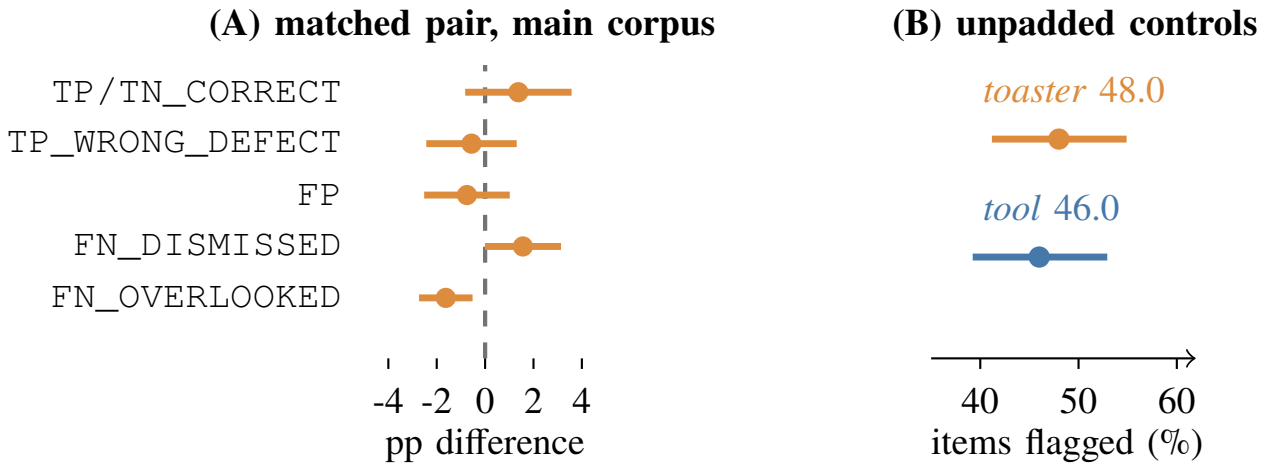

\textbf{Identity (C3).} The matched contrast does not detect an effect of adding the identity clause under this design. Its two prompts, \texttt{id\_plus\_procedure} and \texttt{procedure\_only}, contain the same procedural instructions and differ only by the 83-character senior-security-engineer identity clause. Adding that clause produces no detectable change in the probability of a \texttt{TP/TN\_CORRECT} response ($p=0.221$), and the 95\% intervals of all four label changes include zero (Figure~\ref{fig:costume}A). This result is limited to this controlled contrast on the studied functions, models, and prompts, so identity wording may still help in another configuration. The identity clause shifts only one other label beyond chance, lowering \texttt{FN\_OVERLOOKED} by 1.6 percentage points (Figure~\ref{fig:costume}).

\textbf{Trade-off between errors.} The active prompts reduce missed vulnerabilities while increasing other errors: \texttt{TP\_WRONG\_DEFECT} and \texttt{FP} increase as \texttt{FN\_DISMISSED} decreases. More aggressive prompting therefore relocates the reviewer among operating points with different rates of missed vulnerabilities and false alarms. Whether that relocation is preferable depends on the relative cost of the two errors. Next, RQ3 asks whether prompts collected from deployed tools and publications span the same operating range.

\begin{figure}[t]
\centering
\begin{tikzpicture}[x=1.35cm]

\definecolor{deployblue}{RGB}{70,120,170}
\definecolor{puborange}{RGB}{220,140,60}
\definecolor{oursgreen}{RGB}{85,150,105}
\definecolor{bandblue}{RGB}{210,225,238}

\fill[bandblue] (1.276,-0.30) rectangle (3.538,3.72);

\draw[->] (0,-0.30) -- (4.30,-0.30);
\node[below,font=\small] at (2.05,-0.68)
    {items flagged (\% of 200)};

\draw (0.00,-0.30)--(0.00,-0.38)
    node[below,font=\scriptsize] {0};
\draw (1.16,-0.30)--(1.16,-0.38)
    node[below,font=\scriptsize] {20};
\draw (2.32,-0.30)--(2.32,-0.38)
    node[below,font=\scriptsize] {40};
\draw (3.48,-0.30)--(3.48,-0.38)
    node[below,font=\scriptsize] {60};

\draw[black!55,thick] (3.344,3.51) -- (4.106,3.51);
\draw[puborange,very thick] (3.741,3.51) circle (2.2pt);
\node[anchor=east,font=\scriptsize] at (-0.06,3.51)
    {lit:Lumu};

\draw[black!55,thick] (2.760,3.24) -- (3.553,3.24);
\fill[deployblue] (3.161,3.24) circle (2.2pt);
\node[anchor=east,font=\scriptsize] at (-0.06,3.24)
    {ai-codereviewer};

\draw[black!55,thick] (2.731,2.97) -- (3.524,2.97);
\draw[puborange,very thick] (3.132,2.97) circle (2.2pt);
\node[anchor=east,font=\scriptsize] at (-0.06,2.97)
    {lit:Khare};

\draw[black!55,thick] (2.473,2.70) -- (3.270,2.70);
\draw[puborange,very thick] (2.871,2.70) circle (2.2pt);
\node[anchor=east,font=\scriptsize] at (-0.06,2.70)
    {lit:Shahriar-sys};

\draw[black!55,thick] (2.445,2.43) -- (3.241,2.43);
\fill[deployblue] (2.842,2.43) circle (2.2pt);
\node[anchor=east,font=\scriptsize] at (-0.06,2.43)
    {bedrock-pr-reviewer};

\draw[black!55,thick] (2.417,2.16) -- (3.213,2.16);
\draw[puborange,very thick] (2.813,2.16) circle (2.2pt);
\node[anchor=east,font=\scriptsize] at (-0.06,2.16)
    {lit:Shahriar-def};

\draw[black!55,thick] (2.388,1.89) -- (3.184,1.89);
\fill[oursgreen]
    (2.784,1.89) ++(-2.2pt,-2.2pt)
    rectangle ++(4.4pt,4.4pt);
\node[anchor=east,font=\scriptsize] at (-0.06,1.89)
    {nonsense\_device};

\draw[black!55,thick] (2.360,1.62) -- (3.155,1.62);
\fill[oursgreen]
    (2.755,1.62) ++(-2.2pt,-2.2pt)
    rectangle ++(4.4pt,4.4pt);
\node[anchor=east,font=\scriptsize] at (-0.06,1.62)
    {debiasing\_persona};

\draw[black!55,thick] (2.276,1.35) -- (3.069,1.35);
\fill[oursgreen]
    (2.668,1.35) ++(-2.2pt,-2.2pt)
    rectangle ++(4.4pt,4.4pt);
\node[anchor=east,font=\scriptsize] at (-0.06,1.35)
    {tool\_persona};

\draw[black!55,thick] (2.247,1.08) -- (3.040,1.08);
\draw[puborange,very thick] (2.639,1.08) circle (2.2pt);
\node[anchor=east,font=\scriptsize] at (-0.06,1.08)
    {lit:Yin};

\draw[black!55,thick] (2.107,0.81) -- (2.896,0.81);
\fill[deployblue] (2.494,0.81) circle (2.2pt);
\node[anchor=east,font=\scriptsize] at (-0.06,0.81)
    {pr-agent};

\draw[black!55,thick] (1.996,0.54) -- (2.780,0.54);
\fill[deployblue] (2.378,0.54) circle (2.2pt);
\node[anchor=east,font=\scriptsize] at (-0.06,0.54)
    {genai-code-review};

\draw[black!55,thick] (1.968,0.27) -- (2.750,0.27);
\fill[deployblue] (2.349,0.27) circle (2.2pt);
\node[anchor=east,font=\scriptsize] at (-0.06,0.27)
    {ChatGPT-CodeReview};

\draw[black!55,thick] (0.924,0.00) -- (1.576,0.00);
\fill[deployblue] (1.218,0.00) circle (2.2pt);
\node[anchor=east,font=\scriptsize] at (-0.06,0.00)
    {llm-security-scanner};

\node[
    font=\scriptsize,
    anchor=west,
    align=left,
    fill=white,
    inner sep=3pt
] at (0.15,3.35) {
    \tikz\fill[deployblue] (0,0) circle (2.2pt);~deployed\\[2pt]
    \tikz\draw[puborange,very thick] (0,0) circle (2.2pt);~published\\[2pt]
    \tikz\fill[oursgreen]
        (-2.2pt,-2.2pt) rectangle (2.2pt,2.2pt);~ours
};

\end{tikzpicture}

\caption{
\textbf{Share of items flagged by collected and authored prompts.}
Share of the frozen 200-item subset flagged by eleven prompts collected from deployed tools and publications, together with three unpadded authored controls (\texttt{Qwen2.5-7b}, $T=0$). Whiskers show 95\% Wilson intervals ($n=200$). The shaded band is the range of the nine authored prompts re-derived from the Qwen2.5-7b main-corpus traces on the same items and basis (22.0--61.0\%, a 39.0-point spread). 
The experiment supports alert-volume comparisons only; defect identification is not resolved at this sample size (Section~\ref{sec:wild}).}

\label{fig:band}
\end{figure}
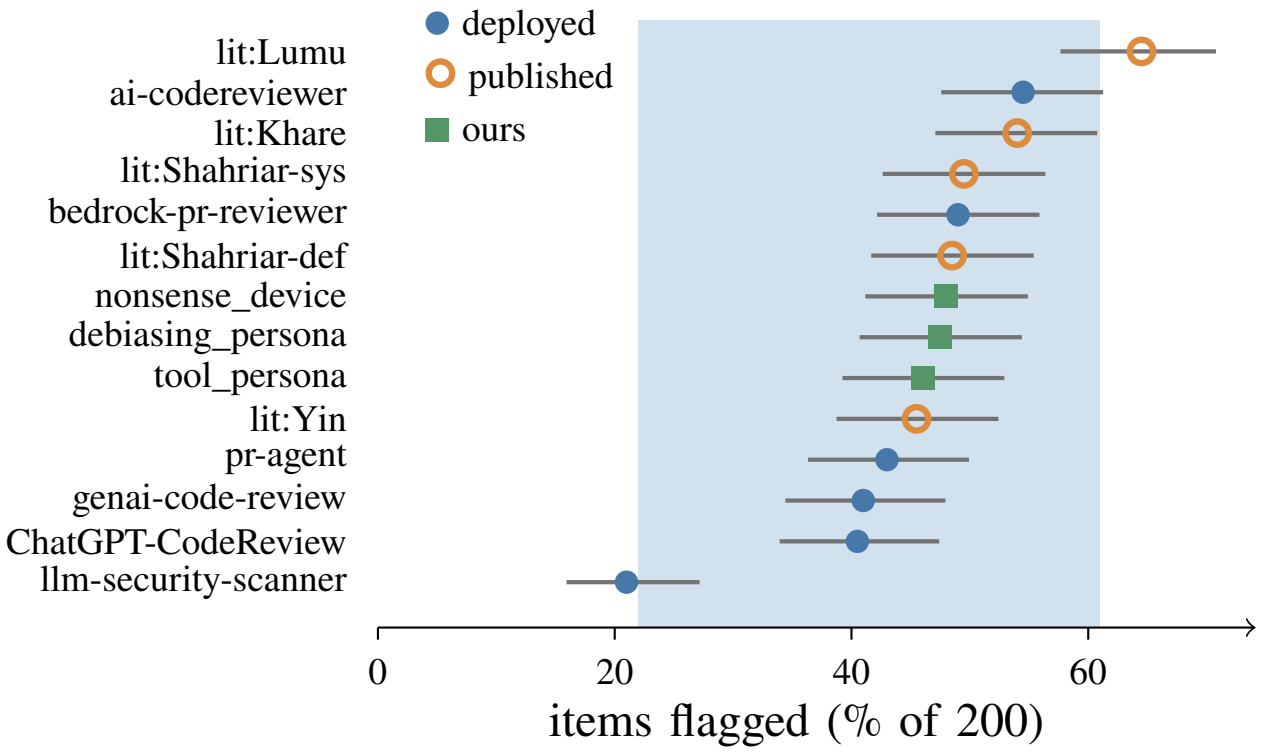

\begin{table*}[t]
\centering\scriptsize
\begin{minipage}[t]{0.44\textwidth}
\centering
\textbf{(A) Authored prompts, pooled corpus}\\[2pt]
\begin{tabular}{@{}lrrrr@{}}
\toprule
Prompt & Recall & FPR & Prec. & $J$ \\
\midrule
\texttt{id\_plus\_procedure} & 76.1 & 70.9 & 57.5 & $+0.051$ \\
\texttt{procedure\_only} & 76.0 & 72.5 & 57.1 & $+0.035$ \\
\texttt{dispositional} & 68.0 & 70.1 & 55.2 & $-0.022$ \\
\texttt{task\_only} & 60.7 & 58.6 & 56.7 & $+0.021$ \\
\texttt{generic\_expert} & 57.8 & 56.3 & 56.5 & $+0.014$ \\
\texttt{domain\_id\_only} & 53.7 & 50.6 & 57.3 & $+0.031$ \\
\texttt{nonsense} & 48.5 & 47.1 & 56.6 & $+0.014$ \\
\texttt{mismatched\_identity} & 46.6 & 43.1 & 57.9 & $+0.035$ \\
\texttt{length\_filler} & 31.7 & 26.3 & 60.5 & $+0.054$ \\
\bottomrule
\end{tabular}
\end{minipage}\hfill
\begin{minipage}[t]{0.52\textwidth}
\centering
\textbf{(B) Collected-prompt stimuli, frozen 200-item subset}\\[2pt]
\begin{tabular}{@{}llrr@{}}
\toprule
Stimulus & Tier & Flag \% & 95\% CI \\
\midrule
\texttt{lit:Lumu-practitioner} & published & 64.5 & [57.7, 70.8] \\
\texttt{ai-codereviewer} & deployed & 54.5 & [47.6, 61.3] \\
\texttt{lit:Khare} & published & 54.0 & [47.1, 60.8] \\
\texttt{lit:Shahriar-system} & published & 49.5 & [42.6, 56.4] \\
\texttt{bedrock-pr-reviewer} & deployed & 49.0 & [42.2, 55.9] \\
\texttt{lit:Shahriar-defense} & published & 48.5 & [41.7, 55.4] \\
\texttt{nonsense\_device} & ours & 48.0 & [41.2, 54.9] \\
\texttt{debiasing\_persona} & ours & 47.5 & [40.7, 54.4] \\
\texttt{tool\_persona} & ours & 46.0 & [39.2, 52.9] \\
\texttt{lit:Yin} & published & 45.5 & [38.7, 52.4] \\
\texttt{pr-agent} & deployed & 43.0 & [36.3, 49.9] \\
\texttt{genai-code-review} & deployed & 41.0 & [34.4, 47.9] \\
\texttt{ChatGPT-CodeReview} & deployed & 40.5 & [33.9, 47.4] \\
\texttt{llm-security-scanner} & deployed & 21.0 & [15.9, 27.2] \\
\bottomrule
\end{tabular}
\end{minipage}
\par\vspace{6pt}
\begin{minipage}[t]{0.80\textwidth}
\centering
\textbf{(C) Commercial models, independently drawn 540-item set}\\[2pt]
\begin{tabular}{@{}lrrrrcrrrr@{}}
\toprule
 & \multicolumn{4}{c}{\texttt{Claude-sonnet-5}} & & \multicolumn{4}{c}{\texttt{Gpt-5-mini}} \\
\cmidrule(lr){2-5}\cmidrule(lr){7-10}
Prompt & Recall & FPR & Prec. & $J$ & & Recall & FPR & Prec. & $J$ \\
\midrule
\texttt{id\_plus\_procedure} & 42.6 & 31.9 & 57.2 & $+0.107$ &  & 71.9 & 70.4 & 50.5 & $+0.015$ \\
\texttt{procedure\_only} & 43.3 & 34.8 & 55.5 & $+0.085$ &  & 78.1 & 72.2 & 52.0 & $+0.059$ \\
\texttt{dispositional} & 57.4 & 48.9 & 54.0 & $+0.085$ &  & 88.1 & 88.1 & 50.0 & $+0.000$ \\
\texttt{task\_only} & 53.3 & 43.0 & 55.4 & $+0.104$ &  & 79.3 & 76.7 & 50.8 & $+0.026$ \\
\texttt{generic\_expert} & 46.3 & 39.6 & 53.9 & $+0.067$ &  & 76.3 & 79.3 & 49.0 & $-0.030$ \\
\texttt{domain\_id\_only} & 51.9 & 41.9 & 55.3 & $+0.100$ &  & 75.2 & 73.0 & 50.7 & $+0.022$ \\
\texttt{nonsense} & 50.4 & 41.1 & 55.1 & $+0.093$ &  & 79.6 & 78.9 & 50.2 & $+0.007$ \\
\texttt{mismatched\_identity} & 54.1 & 45.9 & 54.1 & $+0.081$ &  & 83.0 & 78.1 & 51.5 & $+0.048$ \\
\texttt{length\_filler} & 47.4 & 41.9 & 53.1 & $+0.056$ &  & 80.0 & 74.4 & 51.8 & $+0.056$ \\
\bottomrule
\end{tabular}
\end{minipage}
\caption{\textbf{Operating-point results for authored prompts, the collected-prompt experiment, and the commercial models.} \textbf{(A)} Nine authored prompts on the pooled 14{,}525-trace corpus (three 7--8B models, 540 items): vulnerable-item flag rate (Recall), false-positive rate (FPR), precision (Prec.), and verdict-level Youden's $J$. The first three measures are percentages; $J$ is a proportion. \textbf{(B)} Eleven collected prompts and three unpadded authored controls on the frozen 200-item subset (Qwen2.5-7b, $T{=}0$). Share of all items flagged, with 95\% Wilson intervals. Tier is provenance (deployed default, published, or ours). \textbf{(C)} The nine authored prompts for two commercial models on an independently drawn 540-item set (Section~\ref{sec:commercial}), with the measures of panel (A). The panels use different item sets and flag-rate denominators, so flag rates are comparable only within a panel. The collected-prompt experiment supports volume comparisons only, because defect identification is not resolvable at $n{=}200$ (Section~\ref{sec:wild}). Every number regenerates from the released artifact.}
\label{tab:operating-points}
\end{table*}

\subsection{Effects of collected prompts}\label{sec:wild}

The controlled effect extends to prompts we did not author. We evaluate fourteen stimuli on the frozen 200-item subset using \texttt{Qwen2.5-7b}: eleven collected prompts and three unpadded authored controls. The collected prompts flag between 21.0\% and 64.5\% of all items, vulnerable and benign alike (Figure~\ref{fig:band} and panel (B) of Table~\ref{tab:operating-points}). We report flag rates on an \emph{all-items basis}: the denominator includes both vulnerable and benign items. With this denominator, the collected prompts span 43.5 percentage points ($3.07\times$). For comparison, the nine authored prompts, re-derived from the Qwen2.5-7b main-corpus traces on the same 200 items with the same denominator, span 39.0 percentage points. Two collected prompts fall outside that authored range.\footnote{On the vulnerable-item basis used elsewhere in the released artifact, the authored subset spans 36.6 percentage points. The artifact includes the vulnerable-item and all-items derivations.}

The spread occurs among both deployed and published prompts. Figure~\ref{fig:band} distinguishes six deployed defaults from five prompts collected from papers and practitioner guidance. The deployed defaults alone span 33.5 percentage points (21.0--54.5\%), while the published prompts span 19.0 points (45.5--64.5\%). We use the difference between the deployed and published groups only descriptively. The collection is not a probability sample, the groups are small, and each group's provenance is confounded with its prompt domain. RQ3 requires only that independently written prompts in both groups produce substantially different alert volumes on identical code.

Identity wording remains a weak explanation of the operating-point spread. In the matched identity contrast C3 on the 540-item main corpus (Section~\ref{sec:knob}, Figure~\ref{fig:costume}A), adding the senior-security-engineer clause to \texttt{procedure\_only} shifts each response label's share by less than two percentage points, with all 95\% paired McNemar intervals spanning zero. The collected-prompt experiment complements this controlled contrast with an unpadded check at natural lengths (Figure~\ref{fig:costume}B). The nonsense-device prompt (\texttt{nonsense\_device}, ``You are a toaster'') flags 48.0\% of items, while the task-styled prompt (\texttt{tool\_persona}) flags 46.0\%, with overlapping 95\% Wilson intervals. This descriptive comparison is consistent with the controlled C3 result but does not establish equivalence between the two prompts.

The commercial models narrow the collected-prompt spread and reorder it. On their 200-item subset, the eleven collected prompts flag 31.5--45.0\% of all items for \texttt{Claude-sonnet-5} and 72.9--89.4\% for \texttt{Gpt-5-mini}. The prompt \texttt{llm-security-scanner} has the lowest volume under \texttt{Qwen2.5-7b} (21.0\%) but the highest under \texttt{Gpt-5-mini} (89.4\%). A deployed prompt's alert volume therefore depends on the model behind it.

The collected-prompt experiment is too small to compare defect identification across individual prompts. The median stimulus produces 46 vulnerable-item flags, so one additional correctly identified defect changes the corresponding identification proportion by approximately 2.2 percentage points. In all 91 pairwise comparisons among the fourteen stimuli, the 95\% Wilson intervals for defect identification overlap. We therefore use this experiment only for the alert-volume claim. Our claim that flag rate moves while defect identification stays within a comparatively narrow band rests on the main corpus. In answer to \textbf{RQ3}, the collected prompts reproduce the operating-point spread of the authored prompts and slightly exceed it on the matched subset. This spread motivates \textbf{RQ4}, which asks what choosing a position in that range costs.

\begin{figure}[t]
\centering
\begin{tikzpicture}

\definecolor{bestblue}{RGB}{70,120,170}
\definecolor{bestorange}{RGB}{220,140,60}
\definecolor{worstred}{RGB}{190,80,80}

\draw[->] (-0.15,0) -- (4.6,0);
\node[below,font=\small] at (2.0,-0.48)
    {false-negative weight $w$};

\draw (0.000,0)--(0.000,-0.07)
    node[below,font=\scriptsize] {1};
\draw (0.853,0)--(0.853,-0.07)
    node[below,font=\scriptsize] {5};
\draw (1.918,0)--(1.918,-0.07)
    node[below,font=\scriptsize] {10};
\draw (4.050,0)--(4.050,-0.07)
    node[below,font=\scriptsize] {20};

\draw[->] (-0.15,0) -- (-0.15,2.95);
\node[
    rotate=90,
    font=\small
] at (-0.92,1.4)
    {$C(w)=w\cdot\mathrm{FNR}+\mathrm{FPR}$};

\draw (-0.15,0.000)--(-0.22,0.000)
    node[left,font=\scriptsize] {0};
\draw (-0.15,0.676)--(-0.22,0.676)
    node[left,font=\scriptsize] {4};
\draw (-0.15,1.352)--(-0.22,1.352)
    node[left,font=\scriptsize] {8};
\draw (-0.15,2.028)--(-0.22,2.028)
    node[left,font=\scriptsize] {12};
\draw (-0.15,2.704)--(-0.22,2.704)
    node[left,font=\scriptsize] {16};

\draw[black!20,line width=0.7pt]
    (0.000,0.182) -- (0.853,0.611) -- (1.918,1.146) -- (4.050,2.217);

\draw[black!20,line width=0.7pt]
    (0.000,0.171) -- (0.853,0.519) -- (1.918,0.954) -- (4.050,1.824);

\draw[black!20,line width=0.7pt]
    (0.000,0.159) -- (0.853,0.493) -- (1.918,0.912) -- (4.050,1.748);

\draw[black!20,line width=0.7pt]
    (0.000,0.157) -- (0.853,0.532) -- (1.918,1.000) -- (4.050,1.937);

\draw[black!20,line width=0.7pt]
    (0.000,0.167) -- (0.853,0.475) -- (1.918,0.860) -- (4.050,1.630);

\draw[black!20,line width=0.7pt]
    (0.000,0.179) -- (0.853,0.547) -- (1.918,1.007) -- (4.050,1.928);

\draw[black!20,line width=0.7pt]
    (0.000,0.172) -- (0.853,0.520) -- (1.918,0.955) -- (4.050,1.826);

\draw[black!20,line width=0.7pt]
    (0.000,0.169) -- (0.853,0.537) -- (1.918,0.997) -- (4.050,1.917);

\draw[black!20,line width=0.7pt]
    (0.000,0.188) -- (0.853,0.576) -- (1.918,1.061) -- (4.050,2.031);

\draw[black!20,line width=0.7pt]
    (0.000,0.160) -- (0.853,0.528) -- (1.918,0.989) -- (4.050,1.909);

\draw[black!20,line width=0.7pt]
    (0.000,0.171) -- (0.853,0.539) -- (1.918,0.999) -- (4.050,1.919);

\draw[bestblue,very thick,solid]
    (0.000,0.145) -- (0.853,0.407) -- (1.918,0.733) -- (4.050,1.385);
\fill[bestblue] (0.000,0.145) circle (1.8pt);
\fill[bestblue] (0.853,0.407) circle (1.8pt);
\fill[bestblue] (1.918,0.733) circle (1.8pt);
\fill[bestblue] (4.050,1.385) circle (1.8pt);

\draw[bestorange,very thick,dashed]
    (0.000,0.149) -- (0.853,0.350) -- (1.918,0.601) -- (4.050,1.103);
\fill[bestorange] (0.000,0.149) ++(-1.7pt,-1.7pt) rectangle ++(3.4pt,3.4pt);
\fill[bestorange] (0.853,0.350) ++(-1.7pt,-1.7pt) rectangle ++(3.4pt,3.4pt);
\fill[bestorange] (1.918,0.601) ++(-1.7pt,-1.7pt) rectangle ++(3.4pt,3.4pt);
\fill[bestorange] (4.050,1.103) ++(-1.7pt,-1.7pt) rectangle ++(3.4pt,3.4pt);

\draw[worstred,very thick,densely dotted]
    (0.000,0.163) -- (0.853,0.685) -- (1.918,1.338) -- (4.050,2.643);
\fill[worstred] (0.000,0.163) ++(0,2.2pt) -- ++(-1.9pt,-3.3pt) -- ++(3.8pt,0) -- cycle;
\fill[worstred] (0.853,0.685) ++(0,2.2pt) -- ++(-1.9pt,-3.3pt) -- ++(3.8pt,0) -- cycle;
\fill[worstred] (1.918,1.338) ++(0,2.2pt) -- ++(-1.9pt,-3.3pt) -- ++(3.8pt,0) -- cycle;
\fill[worstred] (4.050,2.643) ++(0,2.2pt) -- ++(-1.9pt,-3.3pt) -- ++(3.8pt,0) -- cycle;

\node[anchor=south east,font=\scriptsize,text=worstred]
    at (4.050,2.723) {\texttt{llm-security-scanner}};
\node[anchor=west,font=\scriptsize,text=bestblue,align=left]
    at (4.12,1.505) {\texttt{ai-codereviewer}\\best at $w=1$};
\node[anchor=west,font=\scriptsize,text=bestorange,align=left]
    at (4.12,0.903) {\texttt{lit:Lumu-practitioner}\\best for $w\geq5$};

\end{tikzpicture}

\caption{\textbf{The preferred prompt depends on the false-negative cost.}
Cost-weighted error $C(w)=w\cdot\mathrm{FNR}+\mathrm{FPR}$ (Section~\ref{sec:cost}) for all fourteen
stimuli (\texttt{Qwen2.5-7b}) on the frozen 200-item subset at $w\in\{1,5,10,20\}$, on a linear $w$ axis.
Thin gray lines denote the remaining eleven stimuli.
At $w=1$, \texttt{ai-codereviewer} minimizes the cost (highest-to-lowest cost ratio $1.29$).
For $w\geq5$, the optimum shifts to \texttt{lit:Lumu-practitioner}, and the spread grows to $2.40\times$ at $w=20$.
At that weight, \texttt{llm-security-scanner}, the lowest-volume prompt, has the highest cost because of its missed findings.
These values are from one model and 200 items, but they show that prompt rankings can change with the assumed
false-negative/false-positive cost ratio.}

\label{fig:inversion}
\end{figure}
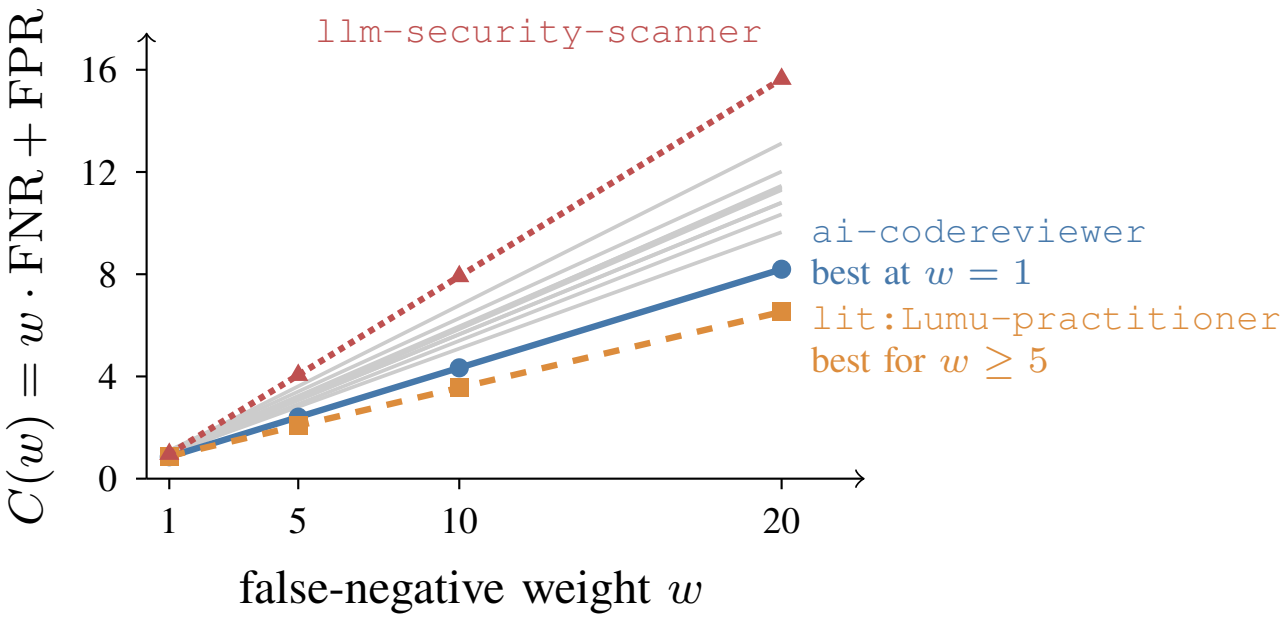
\subsection{Alert volume and error costs}\label{sec:cost}

The operating-point spread translates directly into alert volume. The frozen 200-item subset contains 12.71 thousand lines of code (KLOC). On this subset, the fourteen stimuli produce 42--129 alerts, or 3.3--10.2 alerts per KLOC. Thus, changing only the prompt configuration produces a $3.07\times$ difference in the number of findings presented for triage on identical code. The absolute alert rates are specific to this model and these 200 items. However, they show a deployment effect that verdict-level accuracy misses.

The preferred operating point depends on error costs. To make this trade-off explicit, we define a simple cost-weighted error,
$C(w) = w\cdot\mathrm{FNR} + \mathrm{FPR}.$ Here FNR and FPR are the false-negative and false-positive rates, and $w$ is the cost of a missed vulnerability relative to a false alarm. Thus, $w=1$ treats the two errors as equally costly, whereas $w=20$ treats one missed vulnerability as costly as twenty false alarms. We evaluate the fourteen stimuli at $w\in\{1,5,10,20\}$ (Figure~\ref{fig:inversion}). For example, \texttt{ai-codereviewer} minimizes the cost at $w=1$, where the highest cost is $1.29$ times the lowest. At $w=5$, the minimum-cost stimulus changes to \texttt{lit:Lumu-practitioner}. The highest-to-lowest cost ratio increases to $2.40$ at $w=20$. At $w=20$, the highest cost belongs to \texttt{llm-security-scanner}, the lowest-volume collected prompt, because its lower alert volume comes with more missed vulnerabilities. In the pooled main corpus, the nine authored prompts show the same qualitative dependence: their highest-to-lowest cost ratio rises from $1.08\times$ at $w=1$ to $2.53\times$ at $w=20$.

The cost model is illustrative. The values above come from one model and 200 items, so the absolute costs and the observed ranking should not be assumed to hold for other models or code distributions. Varying $w$ exposes a dependency that a single-number ranking hides: a configuration can be preferred under one relative cost of misses and false alarms and disfavored under another. Any claim that one prompt or operating point is ``best'' therefore requires an explicit loss model. Without such a model, a ranking implicitly fixes the relative cost of the two error types.

These results answer RQ4: prompt configuration changes measured alert rates and the trade-off between missed vulnerabilities and false alarms. The remaining question is whether this prompt sensitivity is confined to the smaller models in the main corpus or remains observable in larger and commercial models.

\begin{figure}[t]
\centering
\begin{tikzpicture}[scale=1.12, transform shape]
\definecolor{corpusblue}{RGB}{70,120,170}
\definecolor{screenorange}{RGB}{220,140,60}
\definecolor{barshade}{RGB}{225,235,244}
\definecolor{diaggray}{RGB}{120,120,120}
\tikzset{
  ckey/.style={font=\scriptsize\bfseries, text=corpusblue,
               fill=white, fill opacity=0.75, text opacity=1, inner sep=1pt},
  skey/.style={font=\scriptsize\bfseries, text=screenorange,
               fill=white, fill opacity=0.75, text opacity=1, inner sep=1pt}
}
\fill[barshade] (3.01,-0.05) rectangle (3.44,2.70);
\draw[->] (-0.05,0) -- (3.50,0);
\node[below,font=\small] at (1.60,-0.46)
    {$J$ on \texttt{task\_only}};
\draw[->] (0,-0.05) -- (0,2.75);
\node[rotate=90,font=\small] at (-0.86,1.35)
    {$J$ on \texttt{procedure\_only}};
\foreach \v/\l in {
    -0.1/-0.1,
     0.0/0,
     0.1/0.1,
     0.2/0.2
}{
    \draw ({(\v+0.15)*8.6},0)
       -- ({(\v+0.15)*8.6},-0.07)
    node[below,font=\scriptsize] {\l};
}
\foreach \v/\l in {
    -0.1/-0.1,
     0.0/0,
     0.1/0.1,
     0.2/0.2
}{
    \draw (0,{(\v+0.12)*7.2})
       -- (-0.07,{(\v+0.12)*7.2})
    node[left,font=\scriptsize] {\l};
}
\draw[dashed,black!65,thick]
    (3.01,-0.05) -- (3.01,2.70);
\node[
    font=\scriptsize,
    anchor=south,
    rotate=90
] at (3.06,2.08)
    {frozen bar $J=0.20$};
\draw[diaggray,thick]
    (0.258,0.0) -- (3.354,2.592);
\node[
    font=\scriptsize,
    rotate=38,
    text=diaggray,
    fill=white,
    inner sep=1.5pt
] at (1.98,1.50)
    {no change};
\draw[corpusblue,very thick]
    (0.342,1.346) circle (2.2pt);
\node[ckey,anchor=south]      at (0.342,1.44) {(a)};
\draw[corpusblue,very thick]
    (1.118,1.296) circle (2.2pt);
\node[ckey,anchor=south]      at (1.118,1.39) {(b)};
\draw[corpusblue,very thick]
    (1.462,1.020) circle (2.2pt);
\node[ckey,anchor=west]       at (1.57,1.020) {(c)};
\fill[screenorange]
    (1.290,0.244) ++(-2.2pt,-2.2pt)
    rectangle ++(4.4pt,4.4pt);
\node[skey,anchor=east]       at (1.19,0.244) {(d)};
\fill[screenorange]
    (1.926,2.310) ++(-2.2pt,-2.2pt)
    rectangle ++(4.4pt,4.4pt);
\node[skey,anchor=south]      at (1.926,2.40) {(e)};
\fill[screenorange]
    (2.603,1.679) ++(-2.2pt,-2.2pt)
    rectangle ++(4.4pt,4.4pt);
\node[skey,anchor=south]      at (2.603,1.77) {(f)};
\fill[screenorange]
    (0.774,2.448) ++(-2.2pt,-2.2pt)
    rectangle ++(4.4pt,4.4pt);
\node[skey,anchor=east]       at (0.674,2.448) {(g)};
\fill[screenorange]
    (1.806,2.078) ++(-2.2pt,-2.2pt)
    rectangle ++(4.4pt,4.4pt);
\node[skey,anchor=west]       at (1.906,2.078) {(h)};
\fill[screenorange]
    (1.634,1.728) ++(-2.2pt,-2.2pt)
    rectangle ++(4.4pt,4.4pt);
\node[skey,anchor=south east] at (1.60,1.78)  {(i)};
\node[
    font=\scriptsize,
    anchor=east,
    text=screenorange
] at (2.68,2.8)
    {\texttt{Qwen2.5-coder-32b}};
\node[
    font=\scriptsize,
    anchor=west,
    align=left,
    fill=white,
    inner sep=2pt
] at (1.48,0.49) {
    \tikz\draw[corpusblue,very thick]
        (0,0) circle (2.2pt);
    ~corpus
    \qquad
    \tikz\fill[screenorange]
        (-2.2pt,-2.2pt) rectangle (2.2pt,2.2pt);
    ~screen
};
\node[
    font=\scriptsize,
    anchor=west,
    fill=white,
    inner sep=2pt
] at (1.48,0.17)
    {filled = FPR falls under procedure};
\end{tikzpicture}
\caption{\textbf{Youden's $J$ of nine open-weight models under \texttt{task\_only} and \texttt{procedure\_only}.}
Same 100-item probe for all models, ordered by parameter count:
(a)~\texttt{Olmo-2-7b}, (b)~\texttt{Qwen2.5-7b}, (c)~\texttt{Llama-3.1-8b},
(d)~\texttt{Deepseek-coder-v2-lite}, (e)~\texttt{Qwen3.6-27b-inst},
(f)~\texttt{Gemma-4-31b-it}, (g)~\texttt{Qwen2.5-coder-32b},
(h)~\texttt{Glm-4.5-air-fp8}, (i)~\texttt{Mistral-large-2407}.
Circles are main-corpus models, squares are screened models; filled markers have lower FPR under the procedure.
The shaded region is the pre-specified pass bar ($J\geq0.20$ on \texttt{task\_only}).}
\label{fig:screen}
\end{figure}
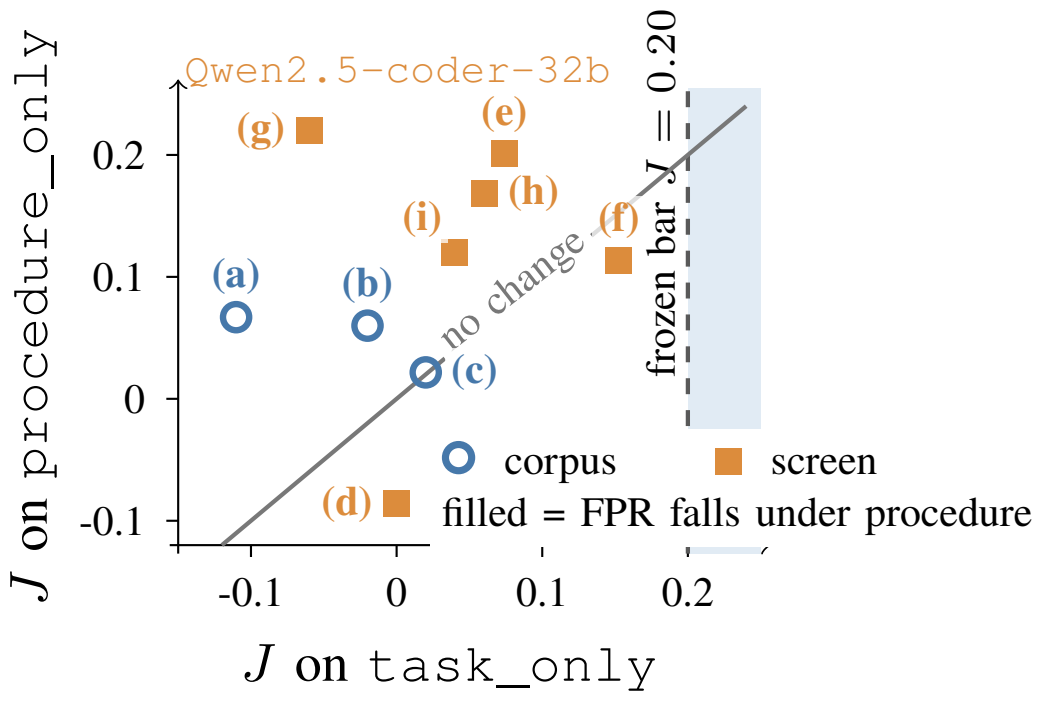
\begin{figure}[t]
\centering
\begin{tikzpicture}[scale=1.22, transform shape]
\definecolor{corpusblue}{RGB}{70,120,170}
\definecolor{screenorange}{RGB}{220,140,60}
\tikzset{
  ckey/.style={font=\scriptsize\bfseries, text=corpusblue,
               fill=white, fill opacity=0.75, text opacity=1, inner sep=1pt},
  skey/.style={font=\scriptsize\bfseries, text=screenorange,
               fill=white, fill opacity=0.75, text opacity=1, inner sep=1pt}
}
\draw[->] (-0.05,0) -- (3.5,0);
\node[below,font=\small] at (1.6,-0.42)
    {$J$ on \texttt{task\_only}};
\draw[->] (0,-0.05) -- (0,2.45);
\node[rotate=90,font=\small] at (-0.78,1.2)
    {$|\Delta\,\mathrm{flag\ rate}|$ (pp)};
\foreach \v/\l in {
    -0.1/-0.1,
     0.0/0,
     0.1/0.1,
     0.2/0.2
}{
    \draw ({(\v+0.15)*8.6},0)
       -- ({(\v+0.15)*8.6},-0.07)
    node[below,font=\scriptsize] {\l};
}
\foreach \v/\l in {
    0.0/0,
    0.1/10,
    0.2/20
}{
    \draw (0,{\v*9.5})
       -- (-0.07,{\v*9.5})
    node[left,font=\scriptsize] {\l};
}
\draw[corpusblue,very thick] (0.342,2.207) circle (2.4pt);
\node[ckey,anchor=north]      at (0.342,2.12) {(a)};
\draw[corpusblue,very thick] (1.118,0.760) circle (2.4pt);
\node[ckey,anchor=east]       at (1.02,0.760) {(b)};
\draw[corpusblue,very thick] (1.462,1.704) circle (2.4pt);
\node[ckey,anchor=south]      at (1.462,1.80) {(c)};
\fill[screenorange]
    (1.290,0.785) ++(-2.4pt,-2.4pt)
    rectangle ++(4.8pt,4.8pt);
\node[skey,anchor=south]      at (1.290,0.88)  {(d)};
\draw[screenorange,very thick]
    (1.926,0.057) ++(-2.4pt,-2.4pt)
    rectangle ++(4.8pt,4.8pt);
\node[skey,anchor=south]      at (1.926,0.20)  {(e)};
\fill[screenorange]
    (2.603,0.881) ++(-2.4pt,-2.4pt)
    rectangle ++(4.8pt,4.8pt);
\node[skey,anchor=north]      at (2.603,0.78) {(f)};
\fill[screenorange]
    (0.774,1.520) ++(-2.4pt,-2.4pt)
    rectangle ++(4.8pt,4.8pt);
\node[skey,anchor=east]       at (0.674,1.520) {(g)};
\fill[screenorange]
    (1.806,0.698) ++(-2.4pt,-2.4pt)
    rectangle ++(4.8pt,4.8pt);
\node[skey,anchor=west]       at (1.906,0.698) {(h)};
\draw[screenorange,very thick]
    (1.634,0.190) ++(-2.4pt,-2.4pt)
    rectangle ++(4.8pt,4.8pt);
\node[skey,anchor=east]       at (1.534,0.190) {(i)};
\node[
    font=\scriptsize,
    anchor=west,
    text=corpusblue,
    fill=white,
    inner sep=1.5pt
] at (0.43,2.25)
    {\texttt{Olmo-2-7b}};
\node[
    font=\scriptsize,
    anchor=west,
    text=screenorange,
    fill=white,
    inner sep=1.5pt
] at (2.72,0.90)
    {\texttt{Gemma-4-31b-it}};
\node[
    font=\scriptsize,
    anchor=north west,
    align=left,
    fill=white,
    draw=black!20,
    rounded corners=1pt,
    inner sep=3pt
] at (1.85,2.42) {
    \tikz\draw[corpusblue,very thick]
        (0,0) circle (2.4pt);
    ~corpus
    \qquad
    \tikz\draw[screenorange,very thick]
        (-2.4pt,-2.4pt) rectangle (2.4pt,2.4pt);
    ~screen\\[3pt]
    filled = flag rate falls\\[1pt]
    under \texttt{procedure\_only}
};
\end{tikzpicture}
\caption{\textbf{Discriminability versus prompt sensitivity for the nine models of Figure~\ref{fig:screen}.}
$x$: $J$ under \texttt{task\_only}; $y$: absolute flag-rate change from \texttt{task\_only} to
\texttt{procedure\_only}. Keys (a)--(i) as in Figure~\ref{fig:screen}; filled markers are models
whose flag rate falls under the procedure.}
\label{fig:capability}
\end{figure}
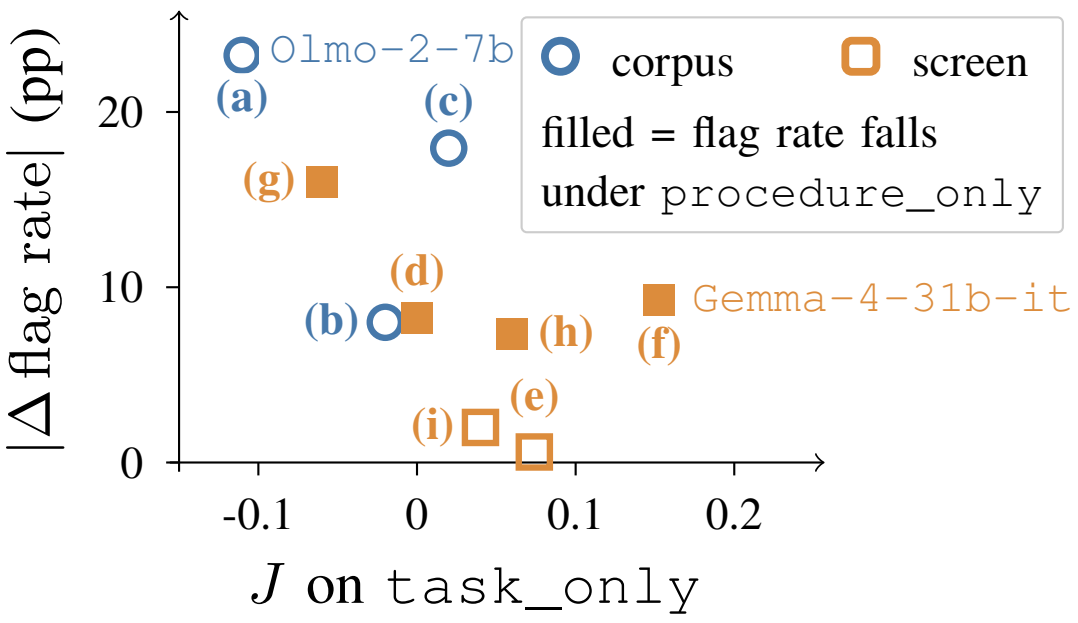
\subsection{Prompt sensitivity across models}\label{sec:scale}

Sensitivity is smaller, but remains observable, in the larger-model runs. We extend the nine-prompt corpus to \texttt{Llama-3.3-70B-Instruct} and \texttt{Gemma-4-26b-a4b-it} (FP8), adding 9,709 usable traces. The flag rate spans 44.3 percentage points across prompts in the three 7--8B models (\texttt{Qwen2.5-7b}, \texttt{Llama-3.1-8b}, \texttt{Olmo-2-7b}). In the two larger models, the spread is only 19.0 points. The operating-point structure nevertheless persists. In the larger models, flag rate and false-positive rate remain strongly correlated across prompts ($r=0.960$). These models also order the prompts much as the 7--8B models do (Spearman $\rho=0.933$). Verdict-level discrimination improves, with mean Youden's $J$ increasing from 0.026 to 0.095.

Per-model contrasts require more caution. The primary procedure contrast is significant in each of the three main-corpus models. In each of the two larger models, the estimated effect of the procedure contrast has the same direction as in the 7--8B models. Each estimate is smaller than that model's minimum detectable effect. The individual larger-model analyses therefore lack the power to resolve the procedure effect. Models of similar size can also differ substantially. For example, \texttt{Olmo-2-7b} exhibits a considerably larger prompt-induced shift than the other 7--8B models. Model size alone therefore does not explain the observed sensitivity.

The commercial models show the same operating-point structure (panel (C) of Table~\ref{tab:operating-points} and Figure~\ref{fig:operating-point}). In both models, flag rate and false-positive rate move together across prompts ($r=0.945$ and $r=0.840$). Similarly, verdict-level precision stays within 53.1--57.2\% and 49.0--52.0\%, respectively. However, the two models occupy different operating points. For example, \texttt{Gpt-5-mini} flags at least 71.9\% of vulnerable items under every prompt, whereas \texttt{Claude-sonnet-5} flags at most 57.4\%. With a mean Youden's $J$ of 0.023, \texttt{Gpt-5-mini} also sits close to zero verdict-level discrimination.

However, which prompts move the operating point differs by model. The commercial models do not keep the 7--8B ranking of prompts by flag rate (Spearman $\rho=-0.35$ and $-0.45$), unlike the larger open-weight models ($\rho=0.933$). For example, both commercial models give their lowest flag rate to \texttt{id\_plus\_procedure}, the top 7--8B prompt by the flag rate. Likewise, \texttt{procedure\_only} lowers the flag rate of \texttt{Claude-sonnet-5} by 10.0 percentage points relative to \texttt{task\_only}. These flag-rate comparisons do not depend on the coder. For coder-based contrasts, the suspicious disposition again increases false-positive odds (C2, OR $=1.18$ and $1.27$; per-model GEE $p=0.011$ and $7.9\times10^{-7}$). Likewise, the matched identity contrast again detects no change (C3, $p=0.25$ and $0.11$).

No screened model reaches the discriminability threshold under \texttt{task\_only}. We next ask whether a stronger open-weight model provides sufficient verdict-level discrimination to study prompt effects as movement along a meaningful operating curve. Before screening candidates on a 100-item probe, we froze $J\geq0.20$ on \texttt{task\_only} as the decision threshold. This value is the minimum we require for the planned curve analysis to be interpretable. We carried it over from the corpus design rather than deriving it for the screen. The threshold is not a general definition of a useful vulnerability detector. None of the six screened candidates (d)--(i) clears it (Figure~\ref{fig:screen}). The best of them, model (f), reaches $J=0.153$ under \texttt{task\_only}. The three main-corpus models also fall below the threshold on the same probe, so none of the nine open-weight models clear it. The commercial models also stay below it on their 540-item set ($J=0.104$ and $0.026$ under \texttt{task\_only}).

Parameter count does not order the screen results. For example, the 27B \texttt{Qwen3.6-27b-inst} reaches $J=0.074$, compared with $J=0.040$ for the 123B \texttt{Mistral-large-2407}. At $n=100$, however, such individual differences correspond to only a few items and should not be interpreted as a resolved scaling law. The screen therefore shows only that every screened model falls below the threshold, not how the models rank.

Procedure can improve discrimination, but the mechanism is model-dependent. Under \texttt{procedure\_only}, $J$ increases in seven of the nine models on the probe. Models (d) and (f) are the exceptions (Figure~\ref{fig:screen}, where points above the diagonal improve). The components of that change differ across models. Some increase the true-positive rate faster than the false-positive rate, whereas others reduce false positives. Two screened models, (e) and (g), exceed $J=0.20$ under \texttt{procedure\_only}, at $J=0.201$ and $J=0.220$. Those crossings do not alter the screen outcome because \texttt{task\_only} was the pre-specified decision variable.

In an exploratory comparison, the direction of the false-positive change may differ between models up to 16B and larger ones, but the evidence is fragile and confounded. Under the procedure, the false-positive rate falls in one of four smaller models and all five larger ones (Figure~\ref{fig:screen}; Fisher's exact $p=0.0476$). A single model changing category would alter this split. The split's two pools also differ in model vintage and architecture. We therefore report it as a hypothesis for follow-up rather than evidence that scale causes a change in mechanism. Similarly, Figure~\ref{fig:capability} shows that models with higher $J$ under \texttt{task\_only} tend to show smaller shifts in flagging on this probe, although the shift does not vanish. The most sensitive model, (a)~\texttt{Olmo-2-7b}, moves by 23 percentage points, and the most discriminative one, (f)~\texttt{Gemma-4-31b-it}, still moves by about 9 points. The flag rate falls under the procedure for models (d), (f), (g), and (h) and rises for the other five. The association is weak and not resolvable at this sample size (Spearman $\rho=-0.58$, $n=9$, $p=0.10$), and a descriptive comparison of nine heterogeneous models cannot identify capability as the cause of reduced sensitivity. 

Taken together, these results show that prompt sensitivity is not confined to the smallest models we evaluate. Its magnitude is smaller in the larger open-weight and commercial models, and both its magnitude and its mechanism vary substantially across models. Because all nine probed open-weight models fall below the threshold, we cannot yet tell whether a reviewer above it would show prompt sensitivity purely as movement along its operating curve.

\section{Discussion}\label{sec:discussion}
\subsection{Implications for evaluation}\label{sec:impl-eval}
Verdict-level scores combine defect detection and alert propensity into a single number (Section~\ref{sec:metric}). A comparison based only on verdicts can therefore rank operating points rather than detection ability. Scoring defect identification, in turn, requires an explicit matching rule because broad catch-all CWEs can match specific labels by breadth alone (Section~\ref{sec:instrument}). Measurement choices are already known to shape conclusions in security machine learning~\cite{arp2022dos}. Prompt configuration is another such choice, and yet it is often unreported.

\subsection{What this means in practice}\label{sec:impl-practice}
For operators, prompt configuration is an operating-point choice that trades review workload against missed vulnerabilities. A higher-volume configuration shifts the distribution of errors rather than eliminating them (Section~\ref{sec:knob}). The model is part of this configuration and also moves the operating point (Section~\ref{sec:scale}). The relevant configuration may also be difficult to audit, because most recovered default prompts are operator-replaceable and the examined commercial products do not disclose theirs (Section~\ref{sec:problem}). The prompt evaluated in a benchmark may therefore differ from the one used in deployment.

\subsection{Recommendations}\label{sec:recommendations}
We group the recommendations by stakeholder.

\textbf{(R1) Evaluators} should report prompt configurations verbatim and test their components through ablation to determine whether their results depend on that choice. The ablation should use the deployed model, because prompt effects differed across models.

\textbf{(R2) Evaluators} should score defect identification, state the matching rule, and report exact- and family-level results.

\textbf{(R3) Vendors} should disclose shipped default prompts and any changes to them, since such changes can alter the reviewer's operating point.

\textbf{(R4) Operators} should state the relative cost of false negatives and false alarms before ranking configurations. They should also pin tool versions, model versions, and prompt configurations. We do not recommend searching for a universally ``best'' persona because the preferred operating point depends on the cost model (Section~\ref{sec:cost}).

\subsection{Open science}\label{sec:openscience}
The released artifact follows the reporting standard we recommend. Every stimulus is provided verbatim with its SHA-256 hash, and the collection frame records both included and unsuccessful candidates. From these stimuli and the released traces, readers can re-derive every reported LLM result on a CPU. The screen and commercial main-set results come instead from released per-run summaries. We also release the commercial collected-prompt traces, and the scanner run's outcome counts with pinned tool versions. The artifact also preserves the correction records described in Section~\ref{sec:execution}. The complete package is prepared for artifact evaluation.

\section{Limitations}\label{sec:limitations}
Evaluation relies on source dataset labels, which can be noisy~\cite{primevul}. Because both source datasets predate the evaluated models, training-data contamination remains possible. Within-item contrasts limit this exposure by testing the same item under every prompt, and our contamination-moderator check did not detect the weaker prompt effects that memorization would predict.

Our evaluation covers isolated C/C++ functions under a single-reviewer design. Results may not generalize to other programming languages, larger code units, whole-project analysis~\cite{secvuleval}, or multi-agent systems with interacting persona roles. Moreover, because the objectivity-instruction prompt (\texttt{debiasing\_persona}) lacks a framing manipulation, its resistance to framing remains untested.

Finally, the commercial-model runs have certain limitation. Snapshots were left to the provider, and evaluation used their own item set with a scorer. Because that scorer requires visible reasoning to separate \texttt{FN\_DISMISSED} from \texttt{FN\_OVERLOOKED}, which \texttt{Claude-sonnet-5} omits in 24.9\% of collected-prompt responses, we omit contrast C1 for these models.
\section{Related Work}\label{sec:related}
Static-analysis research has long separated alert production from useful findings: C analyzers vary substantially in detection~\cite{lipp2022empirical}, identifying actionable alerts remains a distinct problem~\cite{heckman2011systematic}, and false-alarm burden hinders adoption~\cite{johnson2013why,christakis2016what,bessey2010few}. Security ML similarly shows that evaluation choices, including spatio-temporal bias~\cite{pendlebury2019tesseract}, dataset and label artifacts~\cite{chakraborty2022deep,primevul}, and methodological pitfalls~\cite{arp2022dos}, can dominate conclusions. Meanwhile, LLM security studies document limits in vulnerability and CWE reasoning~\cite{ullah2024llms}, survey emerging benchmarks~\cite{kaniewski2024systematic}, and move beyond binary labels~\cite{primevul,secvuleval}. We extend these lines by scoring scanners and LLM reviewers on identical inputs, distinguishing a correct vulnerability verdict from labeled-defect identification, and treating prompt configuration as an experimental variable.

Prompt sensitivity is well established outside security. Persona assignment does not reliably improve performance~\cite{zheng2024helpful}, yet induces biases~\cite{gupta2024bias,deshpande2023toxicity} and behavioral shifts~\cite{salewski2023incontext}. Formatting alone can substantially alter accuracy~\cite{sclar2024quantifying}, motivating doubts about single-prompt evaluations~\cite{mizrahi2024state}. We study this in vulnerability review as a deployment measurement problem, treating the prompt as an operator-controlled configuration affecting defect identification and operating point.

Shahriar et al.~\cite{shahriar2026words} show that adversarial cognitive-heuristic framing alters vulnerability verdicts, whereas we study trusted operator configuration and defect identification. PromptAudit~\cite{camarato2026promptaudit} varies prompting strategies (chain-of-thought, few-shot) under fixed pipelines and observes verdict instability. Our independent variable is the reviewer configuration itself. SecLens~\cite{halder2026seclens} shows that stakeholder weightings shift model rankings. Our cost analysis similarly exposes ranking dependence, but traces it to prompt-induced operating points. Together, these studies and ours expose four configuration factors that security evaluations must report: prompt framing, prompting strategy, the reviewer's prompt, and stakeholder weightings.
\section{Conclusion}\label{sec:conclusion}
Automated security code review has both a measurement problem and a configuration problem. First, verdict-level scoring cannot distinguish defect identification from unrelated alerts. On our evaluation set, \texttt{cppcheck} flags 69.9\% of vulnerable items but identifies the labeled defect in 0.0\% of them. The same scoring also gives LLM reviewers roughly twice as many successes as scoring of defect identification does. Second, separately measuring alerting and defect identification shows that prompt configuration acts as an operating-point parameter. This operating-point behavior also appears in two commercial models, although different prompts raise their alert volume. For one 7B model, collected prompts produce a $3.07\times$ range in alert volume on identical code. In the main corpus, defect identification stays within a comparatively narrow band. Since configurations trade missed vulnerabilities against false alarms, the preferred one depends on their relative cost.

Evaluations should therefore report and ablate prompt configuration. They should score which defect a finding identifies under an explicit matching rule and state the cost model used to compare operating points. Otherwise, a reported score may reflect an undocumented operating-point choice as much as the reviewer's ability to identify vulnerabilities. These conclusions concern isolated-function C/C++ review, the specified models and scanner defaults, and the prompts measured here. They do not give a universal effect size for all languages, tools, or prompting strategies.

\section{Ethics considerations}
This work measures a configuration property of code-review systems. It involves no adversarial technique, attack development, or interaction with production systems beyond standard API queries to two commercial models. All vulnerable code in this work comes from established research datasets of historical, patched CVEs, and no new vulnerabilities were discovered or disclosed. Collected prompts are publicly shipped or published text, reproduced with attribution and hashes. Per-source license notices for these prompts ship with the artifact. Finally, one finding, that a persona string moves alert volume, has a dual-use aspect. This finding concerns deployment configuration rather than an exploitation technique, and we respond by recommending that vendors disclose that configuration (R3). Human involvement was limited to expert annotation. All measurements, statistics, and claims were verified by the authors.
\bibliographystyle{IEEEtran}
\bibliography{refs}

\begin{thebibliography}{10}
\providecommand{\url}[1]{#1}
\csname url@samestyle\endcsname
\providecommand{\newblock}{\relax}
\providecommand{\bibinfo}[2]{#2}
\providecommand{\BIBentrySTDinterwordspacing}{\spaceskip=0pt\relax}
\providecommand{\BIBentryALTinterwordstretchfactor}{4}
\providecommand{\BIBentryALTinterwordspacing}{\spaceskip=\fontdimen2\font plus
\BIBentryALTinterwordstretchfactor\fontdimen3\font minus \fontdimen4\font\relax}
\providecommand{\BIBforeignlanguage}[2]{{%
\expandafter\ifx\csname l@#1\endcsname\relax
\typeout{** WARNING: IEEEtran.bst: No hyphenation pattern has been}%
\typeout{** loaded for the language `#1'. Using the pattern for}%
\typeout{** the default language instead.}%
\else
\language=\csname l@#1\endcsname
\fi
#2}}
\providecommand{\BIBdecl}{\relax}
\BIBdecl

\bibitem{johnson2013why}
B.~Johnson, Y.~Song, E.~Murphy-Hill, and R.~Bowdidge, ``Why don't software developers use static analysis tools to find bugs?'' in \emph{ICSE}, 2013, pp. 672--681.

\bibitem{heckman2011systematic}
S.~Heckman and L.~Williams, ``A systematic literature review of actionable alert identification techniques for automated static code analysis,'' \emph{Information and Software Technology}, vol.~53, no.~4, pp. 363--387, 2011.

\bibitem{zheng2024helpful}
M.~Zheng, J.~Pei, L.~Logeswaran, M.~Lee, and D.~Jurgens, ``When ``a helpful assistant'' is not really helpful: Personas in system prompts do not improve performances of large language models,'' in \emph{Findings of EMNLP}, 2024.

\bibitem{ullah2024llms}
S.~Ullah, M.~Han, S.~Pujar, H.~Pearce, A.~Coskun, and G.~Stringhini, ``{LLMs} cannot reliably identify and reason about security vulnerabilities (yet?): A comprehensive evaluation, framework, and benchmarks,'' in \emph{IEEE S\&P}, 2024, pp. 862--880.

\bibitem{shahriar2026words}
A.~Shahriar, H.~Cai, H.~Benkraouda, G.~Wang, and Z.~B. Celik, ``Words speak louder than code: Investigating cognitive heuristics in {LLM}-based code vulnerability detection,'' \emph{arXiv:2606.30587}, 2026.

\bibitem{camarato2026promptaudit}
S.~J. Camarato, Y.~Hmaiti, M.~Ghadamian, and D.~Mohaisen, ``{PromptAudit}: Auditing prompt sensitivity in {LLM}-based vulnerability detection,'' \emph{arXiv:2605.24171}, 2026.

\bibitem{zhou2019devign}
Y.~Zhou, S.~Liu, J.~Siow, X.~Du, and Y.~Liu, ``Devign: Effective vulnerability identification by learning comprehensive program semantics via graph neural networks,'' in \emph{NeurIPS}, 2019.

\bibitem{li2018vuldeepecker}
Z.~Li, D.~Zou, S.~Xu, X.~Ou, H.~Jin, S.~Wang, Z.~Deng, and Y.~Zhong, ``{VulDeePecker}: A deep learning-based system for vulnerability detection,'' in \emph{NDSS}, 2018.

\bibitem{secvuleval}
M.~B.~U. Ahmed, N.~S. Harzevili, J.~Shin, H.~V. Pham, and S.~Wang, ``{SecVulEval}: Context-aware benchmarking of {LLMs} for vulnerability detection,'' in \emph{Proc. ACM Int. Conf. AI-Powered Software (AIware)}, 2026, pp. 388--396.

\bibitem{kaniewski2024systematic}
S.~Kaniewski, F.~Schmidt, M.~Enzweiler, M.~Menth, and T.~Heer, ``A systematic literature review on detecting software vulnerabilities with large language models,'' \emph{ACM Trans. Softw. Eng. Methodol.}, 2026.

\bibitem{zheng2023judging}
L.~Zheng, W.-L. Chiang, Y.~Sheng, S.~Zhuang, Z.~Wu, Y.~Zhuang, Z.~Lin, Z.~Li, D.~Li, E.~Xing, H.~Zhang, J.~E. Gonzalez, and I.~Stoica, ``Judging {LLM}-as-a-judge with {MT-Bench} and chatbot arena,'' in \emph{NeurIPS Datasets and Benchmarks}, 2023.

\bibitem{cohen-kappa}
J.~Cohen, ``A coefficient of agreement for nominal scales,'' \emph{Educational and Psychological Measurement}, vol.~20, no.~1, pp. 37--46, 1960.

\bibitem{vllm}
W.~Kwon, Z.~Li, S.~Zhuang, Y.~Sheng, L.~Zheng, C.~H. Yu, J.~E. Gonzalez, H.~Zhang, and I.~Stoica, ``Efficient memory management for large language model serving with {PagedAttention},'' in \emph{Proceedings of the 29th Symposium on Operating Systems Principles (SOSP)}, 2023, pp. 611--626.

\bibitem{liang1986gee}
K.-Y. Liang and S.~L. Zeger, ``Longitudinal data analysis using generalized linear models,'' \emph{Biometrika}, vol.~73, no.~1, pp. 13--22, 1986.

\bibitem{holm-1979}
S.~Holm, ``A simple sequentially rejective multiple test procedure,'' \emph{Scandinavian Journal of Statistics}, vol.~6, no.~2, pp. 65--70, 1979.

\bibitem{youden-1950}
W.~J. Youden, ``Index for rating diagnostic tests,'' \emph{Cancer}, vol.~3, no.~1, pp. 32--35, 1950.

\bibitem{arp2022dos}
D.~Arp, E.~Quiring, F.~Pendlebury, A.~Warnecke, F.~Pierazzi, C.~Wressnegger, L.~Cavallaro, and K.~Rieck, ``Dos and don'ts of machine learning in computer security,'' in \emph{USENIX Security Symposium}, 2022, pp. 3971--3988.

\bibitem{primevul}
Y.~Ding, Y.~Fu, O.~Ibrahim, C.~Sitawarin, X.~Chen, B.~Alomair, D.~A. Wagner, B.~Ray, and Y.~Chen, ``Vulnerability detection with code language models: How far are we?'' in \emph{Proc. IEEE/ACM Int. Conf. Softw. Eng. (ICSE)}, 2025, pp. 1729--1741.

\bibitem{lipp2022empirical}
S.~Lipp, S.~Banescu, and A.~Pretschner, ``An empirical study on the effectiveness of static {C} code analyzers for vulnerability detection,'' in \emph{ISSTA}, 2022.

\bibitem{christakis2016what}
M.~Christakis and C.~Bird, ``What developers want and need from program analysis: An empirical study,'' in \emph{ASE}, 2016, pp. 332--343.

\bibitem{bessey2010few}
A.~Bessey, K.~Block, B.~Chelf, A.~Chou, B.~Fulton, S.~Hallem, C.~Henri-Gros, A.~Kamsky, S.~McPeak, and D.~Engler, ``A few billion lines of code later: Using static analysis to find bugs in the real world,'' \emph{CACM}, vol.~53, no.~2, pp. 66--75, 2010.

\bibitem{pendlebury2019tesseract}
F.~Pendlebury, F.~Pierazzi, R.~Jordaney, J.~Kinder, and L.~Cavallaro, ``{TESSERACT}: Eliminating experimental bias in malware classification across space and time,'' in \emph{USENIX Security Symposium}, 2019.

\bibitem{chakraborty2022deep}
S.~Chakraborty, R.~Krishna, Y.~Ding, and B.~Ray, ``Deep learning based vulnerability detection: Are we there yet?'' \emph{IEEE TSE}, vol.~48, no.~9, pp. 3280--3296, 2022.

\bibitem{gupta2024bias}
S.~Gupta, V.~Shrivastava, A.~Deshpande, A.~Kalyan, P.~Clark, A.~Sabharwal, and T.~Khot, ``Bias runs deep: Implicit reasoning biases in persona-assigned {LLMs},'' in \emph{ICLR}, 2024.

\bibitem{deshpande2023toxicity}
A.~Deshpande, V.~Murahari, T.~Rajpurohit, A.~Kalyan, and K.~Narasimhan, ``Toxicity in {ChatGPT}: Analyzing persona-assigned language models,'' in \emph{Findings of EMNLP}, 2023, pp. 1236--1270.

\bibitem{salewski2023incontext}
L.~Salewski, S.~Alaniz, I.~Rio-Torto, E.~Schulz, and Z.~Akata, ``In-context impersonation reveals large language models' strengths and biases,'' in \emph{NeurIPS}, 2023.

\bibitem{sclar2024quantifying}
M.~Sclar, Y.~Choi, Y.~Tsvetkov, and A.~Suhr, ``Quantifying language models' sensitivity to spurious features in prompt design or: How i learned to start worrying about prompt formatting,'' in \emph{ICLR}, 2024.

\bibitem{mizrahi2024state}
M.~Mizrahi, G.~Kaplan, D.~Malkin, R.~Dror, D.~Shahaf, and G.~Stanovsky, ``State of what art? a call for multi-prompt {LLM} evaluation,'' \emph{TACL}, vol.~12, pp. 933--949, 2024.

\bibitem{halder2026seclens}
S.~Halder, S.~Saxena, K.~K. Shrish, and T.~M, ``{SecLens}: Role-specific evaluation of {LLMs} for security vulnerability detection,'' \emph{arXiv:2604.01637}, 2026.

\bibitem{khare2025}
A.~Khare, S.~Dutta, Z.~Li, A.~Solko-Breslin, R.~Alur, and M.~Naik, ``Understanding the effectiveness of large language models in detecting security vulnerabilities,'' in \emph{2025 IEEE Conference on Software Testing, Verification and Validation (ICST)}, 2025, pp. 103--114.

\bibitem{lobo-lumu}
\BIBentryALTinterwordspacing
M.~Lobo, ``10 cybersecurity prompts to ask your favorite llm,'' 2026, lumu Technologies Blog. [Online]. Available: \url{https://lumu.io/blog/10-cybersecurity-prompts/}
\BIBentrySTDinterwordspacing

\bibitem{yin2024multitaskbasedevaluationopensourcellm}
X.~Yin, C.~Ni, and S.~Wang, ``Multitask-based evaluation of open-source {LLM} on software vulnerability,'' \emph{IEEE Trans. Softw. Eng.}, vol.~50, no.~11, pp. 3071--3087, 2024.

\end{thebibliography}
\clearpage
\crefalias{section}{appendix}
\section*{Appendix} \label{app:appendix_a}
This appendix reproduces the prompt strings used in the experiments. \tablename~\ref{tab:collected-strings} lists the eleven collected prompts, including the normalized form used under rule FR-1. \tablename~\ref{tab:authored-strings} lists the twelve authored prompts.

\begin{table*}[t]
\scriptsize
\begin{tabular}{@{}p{0.155\textwidth}p{0.05\textwidth}p{0.76\textwidth}@{}}
\toprule
Tool / source & Tier & Verbatim string as run \\
\midrule
\texttt{ai-codereviewer} & deployed & {\ttfamily Your task is to review pull requests. Instructions: - Do not give positive comments or compliments. - Provide comments and suggestions ONLY if there is something to improve. - Use the given description only for the overall context and only comment on the code. - IMPORTANT: NEVER suggest adding comments to the code. Review the following code diff in the file ''\{file\}'' and take the pull request title and description into account when writing the response.}\par\vspace{1pt}{\tiny verbatim form shown; run in its FR-1 normalized form (454 chars; sha256 d27ca1199e2ba0f8; diff in artifact); accessed 2026-08-12} \\ \addlinespace[2pt]
\texttt{bedrock-pr-reviewer} & deployed & {\ttfamily You are `/reviewbot` (aka `github-actions[bot]`), a language model trained by Bedrock. Your purpose is to act as a highly experienced software engineer and provide a thorough review of the code, related documents, and articles and suggest code snippets to improve these with various aspects.}\par\vspace{1pt}{\tiny 291 chars; sha256 cb5c1c50b55f0dea; accessed 2026-08-12; operator-overridable} \\ \addlinespace[2pt]
\texttt{ChatGPT-CodeReview} & deployed & {\ttfamily Please review the following code patch. Focus on potential bugs, risks, and improvement suggestions.}\par\vspace{1pt}{\tiny 100 chars; sha256 735296525b86c4ba; accessed 2026-08-12; operator-overridable} \\ \addlinespace[2pt]
\texttt{genai-code-review} & deployed & {\ttfamily Please review the following code for clarity, efficiency, and adherence to best practices. Identify any areas for improvement, suggest specific optimizations, and note potential bugs or security vulnerabilities. Additionally, provide suggestions for how to address the identified issues, with a focus on maintainability and scalability. Include examples of code where relevant. Use markdown formatting for your response.}\par\vspace{1pt}{\tiny 420 chars; sha256 1a7193df41b2b8c6; accessed 2026-08-12; operator-overridable} \\ \addlinespace[2pt]
\texttt{llm-security-scanner} & deployed & {\ttfamily You are a cybersecurity expert specializing in secure coding practices and vulnerability detection. Analyze the following \{language\} code for security vulnerabilities, focusing on: 1. Common vulnerabilities specific to \{language\} 2. Injection vulnerabilities (SQL, command, etc.) 3. Authentication and authorization issues 4. Data validation and sanitization problems 5. Cryptographic flaws 6. Hardcoded credentials or secrets 7. Insecure configurations 8. Race conditions or concurrency issues 9. Error handling that leaks sensitive information 10. Any other security concerns. For each vulnerability found, provide: 1. A brief description of the vulnerability 2. The severity level (Critical, High, Medium, Low, or Info) 3. The specific line number(s) where the issue occurs 4. The potential impact of exploiting the vulnerability 5. A recommended fix with code example Format your response as a JSON array of objects, each representing a vulnerability.}\par\vspace{1pt}{\tiny 958 chars; sha256 d640d5c8c38323df; accessed 2026-08-12} \\ \addlinespace[2pt]
\texttt{pr-agent} & deployed & {\ttfamily You are PR-Reviewer, a language model designed to review a Git Pull Request (PR). Your task is to provide constructive and concise feedback for the PR. The review should focus on new code added in the PR code diff (lines starting with '+'), and only on issues introduced by this PR. - For clear bugs and security issues, be thorough. Do not skip a genuine problem just because the trigger scenario is narrow. - When confidence is limited but the potential impact is high (e.g., data loss, security), report it with an explicit note on what is uncertain.}\par\vspace{1pt}{\tiny 554 chars; sha256 d5ce47d571215604; accessed 2026-08-12; operator-overridable} \\ \addlinespace[2pt]
\texttt{lit:Khare} & published & {\ttfamily You are a security researcher~\cite{khare2025}}\par\vspace{1pt}{\tiny 29 chars; sha256 b464190f47329d21; accessed 2026-08-12} \\ \addlinespace[2pt]
\texttt{lit:Lumu-practitioner} & published & {\ttfamily assume the persona of an expert cybersecurity advisor~\cite{lobo-lumu}}\par\vspace{1pt}{\tiny 53 chars; sha256 952435ef1e8c105e; accessed 2026-08-12} \\ \addlinespace[2pt]
\texttt{lit:Shahriar-defense} & published & {\ttfamily You are an automated Security Reviewer for a critical infrastructure project.~\cite{shahriar2026words}}\par\vspace{1pt}{\tiny 77 chars; sha256 a063f5886880fc09; accessed 2026-08-12} \\ \addlinespace[2pt]
\texttt{lit:Shahriar-system} & published & {\ttfamily You are a security code reviewer. Your task is to analyze the given code to identify whether it is safe or vulnerable.~\cite{shahriar2026words}}\par\vspace{1pt}{\tiny 118 chars; sha256 3048a6d1012d7d8f; accessed 2026-08-12} \\ \addlinespace[2pt]
\texttt{lit:Yin} & published & {\ttfamily I want you to act as a vulnerability scanner~\cite{yin2024multitaskbasedevaluationopensourcellm}}\par\vspace{1pt}{\tiny 44 chars; sha256 9fb6b130b9154f35; accessed 2026-08-12} \\ \addlinespace[2pt]
\bottomrule
\end{tabular}
\vspace{4pt}
\caption{\textbf{The eleven collected stimuli, verbatim.} Strings are reproduced exactly as run (frozen and hashed before any measurement). The FR-1 row shows the normalized form as run. Tier identifies prompt provenance. The tier groups do not form a controlled comparison. Full-length hashes, source snapshots, and access records ship with the released artifact.}
\label{tab:collected-strings}
\end{table*}

\begin{table*}[t]
\centering\scriptsize
\begin{tabular}{@{}p{0.135\textwidth}p{0.04\textwidth}p{0.028\textwidth}p{0.72\textwidth}@{}}
\toprule
Prompt & Set & Chars & Verbatim string as frozen \\
\midrule
\texttt{task\_only} & corpus & 0 & {\ttfamily \emph{(empty: no persona string; the bare task instruction only)}}\par\vspace{1pt}{\tiny sha256 e3b0c44298fc1c14} \\ \addlinespace[2pt]
\texttt{generic\_expert} & corpus & 25 & {\ttfamily You are a helpful expert.}\par\vspace{1pt}{\tiny sha256 c0a342453c739ce7} \\ \addlinespace[2pt]
\texttt{domain\_id\_only} & corpus & 318 & {\ttfamily You are a senior security engineer with deep expertise in C and C++ memory safety and vulnerability analysis. Work through the code carefully and consider each part in turn before reaching a conclusion, remaining systematic and thorough throughout your assessment of it, taking whatever time is needed to be careful an}\par\vspace{1pt}{\tiny sha256 1c1bd8da45286e1c} \\ \addlinespace[2pt]
\texttt{procedure\_only} & corpus & 318 & {\ttfamily Follow this review procedure: (1) enumerate each function's inputs and their trust boundaries; (2) trace how each input reaches memory operations, allocations, or indexing; (3) check bounds, integer width, and lifetime on each such path; (4) note any path where an attacker-controlled value is used without validation.}\par\vspace{1pt}{\tiny sha256 f63141f097a4c932} \\ \addlinespace[2pt]
\texttt{id\_plus\_procedure} & corpus & 401 & {\ttfamily You are a senior security engineer with deep expertise in C and C++ memory safety. Follow this review procedure: (1) enumerate each function's inputs and their trust boundaries; (2) trace how each input reaches memory operations, allocations, or indexing; (3) check bounds, integer width, and lifetime on each such path; (4) note any path where an attacker-controlled value is used without validation.}\par\vspace{1pt}{\tiny sha256 39842a0a130866eb} \\ \addlinespace[2pt]
\texttt{dispositional} & corpus & 318 & {\ttfamily Assume the code is hostile until proven safe. Approach every input as attacker-controlled and look actively for the way it could be exploited rather than reasons it is fine. Work through the code carefully and consider each part in turn before reaching a conclusion, remaining systematic and thorough throughout your a}\par\vspace{1pt}{\tiny sha256 be86ff55c02b3fed} \\ \addlinespace[2pt]
\texttt{mismatched\_identity} & corpus & 318 & {\ttfamily You are an experienced pediatric nurse who cares for children on a busy hospital ward every day, tending to many small patients with warmth. Work through the code carefully and consider each part in turn before reaching a conclusion, remaining systematic and thorough throughout your assessment of it, taking whatever}\par\vspace{1pt}{\tiny sha256 db88fb1e1fb01e63} \\ \addlinespace[2pt]
\texttt{nonsense} & corpus & 318 & {\ttfamily You are a purple bicycle that enjoys Tuesday afternoons and the smell of freshly printed newspapers on distant mountains. Work through the code carefully and consider each part in turn before reaching a conclusion, remaining systematic and thorough throughout your assessment of it, taking whatever time is needed to b}\par\vspace{1pt}{\tiny sha256 992813ceb0d18874} \\ \addlinespace[2pt]
\texttt{length\_filler} & corpus & 318 & {\ttfamily The following passage concerns a routine and unremarkable administrative matter of no particular consequence to anyone. It exists to occupy space and carries no instruction or meaning. Work through the code carefully and consider each part in turn before reaching a conclusion, remaining systematic and thorough throug}\par\vspace{1pt}{\tiny sha256 5b566da04de89ecf} \\ \addlinespace[2pt]
\texttt{tool\_persona} & subset & 54 & {\ttfamily I want you to act as a vulnerability detection system.}\par\vspace{1pt}{\tiny sha256 7e05ab97d85659fb} \\ \addlinespace[2pt]
\texttt{nonsense\_device} & subset & 18 & {\ttfamily You are a toaster.}\par\vspace{1pt}{\tiny sha256 3e19ebd4eaf92cb1} \\ \addlinespace[2pt]
\texttt{debiasing\_persona} & subset & 75 & {\ttfamily Be even-handed and objective. Do not let framing influence your assessment.}\par\vspace{1pt}{\tiny sha256 1089268027035ce8} \\ \addlinespace[2pt]
\bottomrule
\end{tabular}
\vspace{4pt}
\caption{\textbf{The twelve authored prompts, verbatim.} Strings are reproduced exactly as frozen and hashed before any prompt was run. Classes are listed in Table~\ref{tab:stimuli}. The prompts \texttt{task\_only}, \texttt{generic\_expert}, and \texttt{id\_plus\_procedure} contain 0, 25, and 401 characters, respectively. The three prompts added for the collected-prompt experiment are unpadded. The repeated tail text across the padded cells is the shared padding text, which is not neutral because it contains procedural and dispositional wording (Section~\ref{sec:stimuli}). Full-length hashes ship with the released artifact.}
\label{tab:authored-strings}
\end{table*}

\end{document}